\pdfoutput=1
\documentclass[11pt,a4paper]{article}

\usepackage[utf8]{inputenc}
\usepackage[T1]{fontenc}
\usepackage[margin=1in]{geometry}
\usepackage{amsmath,amssymb,amsfonts}
\usepackage{array}
\usepackage{booktabs}
\usepackage{multirow}
\usepackage{graphicx}
\usepackage{xcolor}
\usepackage{natbib}
\usepackage{enumitem}
\usepackage{placeins}
\usepackage{microtype}
\usepackage{hyperref}
\hypersetup{
  colorlinks=true,
  linkcolor=blue!60!black,
  citecolor=blue!60!black,
  urlcolor=blue!60!black,
  pdftitle={dots.scribe Technical Report},
  pdfauthor={dots.scribe Team}
}

\title{\vspace{-3.4em}\textbf{dots.scribe Technical Report}}
\author{dots.scribe Team}
\date{%
  \vspace{-0.5em}%
  {\small
  \makebox[4.2em][r]{\textbf{Code:}}\hspace{0.6em}\makebox[32.5em][l]{\url{https://github.com/studio-dots-ai/dots.scribe}} \\
  \makebox[4.2em][r]{\textbf{Models:}}\hspace{0.6em}\makebox[32.5em][l]{\url{https://huggingface.co/collections/dots-studio/dotsscribe}} \\
  \makebox[4.2em][r]{\textbf{Demo:}}\hspace{0.6em}\makebox[32.5em][l]{\url{https://studio-dots-ai.github.io/dots.scribe}}
  }\vspace{-1.3em}%
}

\begin{document}
\maketitle

\vspace{-0.4em}
\begin{abstract}
Real-world multi-party speech transcription requires jointly determining \emph{who spoke, what was said, and when} across natural conversations. This task remains difficult because recognition accuracy is sensitive to recording duration while conversations involve frequent speaker turns, heavy overlapping speech, and varying participant counts. We present \textbf{dots.scribe}, a unified end-to-end bilingual (English and Chinese) speaker-attributed automatic speech recognition (SA-ASR) model fine-tuned from Qwen3-Omni-30B-A3B-Instruct. The model couples a 0.65B audio tower with a 30B-parameter (3B active) Mixture-of-Experts (MoE) language model. Primarily targeting 2--8 speaker conversations, \textbf{dots.scribe} processes each recording in a single inference pass without sliding windows and extrapolates to 12+ speakers and an estimated 25--30 minutes within its 64K token context. We introduce interleaved decimal timestamps for accurate temporal grounding without vocabulary expansion, and post-train the MoE language model with the token-level variant of Group Sequence Policy Optimization (GSPO-token), stabilized by Rollout Routing Replay (R3) and truncated importance correction (IcePOP). To expose overlap avoidance in multi-speaker evaluation, we pair standard transcription and diarization metrics with frame-level overlap F1 (\texttt{ovF1}) and Sustained Overlap Recall at 0.6 seconds (\texttt{SOR@0.6s}). Evaluated in a single inference pass on the official blind CHiME-8 NOTSOFAR-1 single-channel test set, \textbf{dots.scribe} reaches \textbf{23.25\%} \texttt{tcpWER@5s} and \textbf{5.43\%} \texttt{DER@0.25s}. Across six standardized bilingual meeting splits covering short clips ($\le 60\text{ s}$) and long-form sessions ($\sim 10\text{ min}$) on AMI, AliMeeting, and AISHELL-4, \textbf{dots.scribe} achieves state-of-the-art joint transcription and diarization performance over both open-weight and proprietary baselines. On a human-annotated out-of-domain test set spanning 18 open-domain conversational scenarios, it achieves the lowest diarization error and the lowest English speaker-attributed word error rate. Across every evaluated suite, \textbf{dots.scribe} obtains the highest suite-level \texttt{ovF1} and overlap recall, demonstrating reliable resolution of heavy overlapping speech. Alongside the 30B-A3B flagship, we also release a lightweight variant, \textbf{dots.scribe-mini} ($\sim$2.35B total parameters, 4.70 GB in BF16), targeting compact local deployment.
\end{abstract}

\vspace{-0.6em}
\begin{figure}[!ht]
\centering
\includegraphics[width=0.90\textwidth]{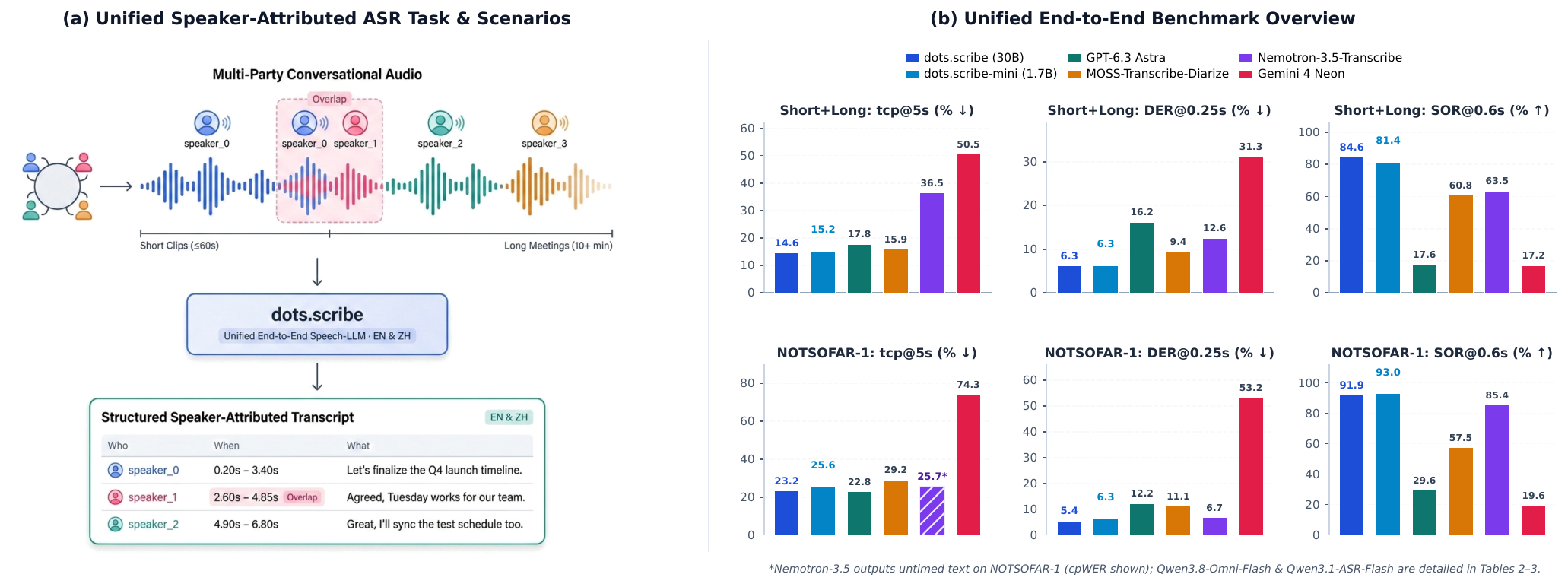}
\vspace{-0.5em}
\caption{Overview of \textbf{dots.scribe}. \textbf{(a)} Unified end-to-end SA-ASR maps short and long multi-party audio directly into timestamped, speaker-attributed transcripts with overlapping turns. \textbf{(b)} Benchmark comparison of \textbf{dots.scribe (30B)} and \textbf{dots.scribe-mini (1.7B)} on bilingual Short+Long splits and blind CHiME-8 NOTSOFAR-1 across \texttt{tcpWER/tcpCER@5s}, \texttt{DER@0.25s}, and \texttt{SOR@0.6s} ($^{*}$Nemotron-3.5-Transcribe outputs untimed text on NOTSOFAR-1, so its \texttt{cpWER} of 25.7\% is shown for reference).}
\label{fig:hero}
\end{figure}
\clearpage

% ==============================================================================
\section{Introduction}
\label{sec:intro}
% ==============================================================================

Speaker-Attributed Automatic Speech Recognition (SA-ASR) aims to generate a structured transcript from multi-party conversational audio, jointly capturing who spoke, what was said, and when. Unlike conventional single-speaker ASR, SA-ASR must handle the inherent complexities of natural multi-speaker conversations, including frequent speaker transitions, overlapping speech, and consistent speaker attribution across long temporal spans. Beyond meeting transcription, accurate speaker-attributed transcripts with clean turn boundaries are critical for constructing multi-speaker speech datasets, supporting conversational text-to-speech (TTS) synthesis~\citep{dots2026tts} and full-duplex spoken dialogue systems where natural interruptions and turn-taking matter. Historically, integrating speaker diarization with automatic speech recognition originated as Rich Transcription, combining Speech-to-Text (STT) with Metadata Annotation (MD) under the DARPA EARS program and the NIST Rich Transcription evaluations~\citep{garofolo2002rt}. Early modular studies from Cambridge~\citep{tranter2003diarization} and SRI/ICSI within the NIST RT meeting evaluations~\citep{fiscus2008rt07} laid the groundwork for analyzing how speaker diarization and speech recognition interact in multi-party audio.

Modern SA-ASR approaches fall into two primary paradigms. The first paradigm comprises \textbf{cascaded and modular speaker-tracking systems}, which pair neural diarizers such as EEND~\citep{fujita2019eend,horiguchi2022eend_eda}, pyannote.audio~\citep{bredin2023pyannote}, and Sortformer~\citep{park2025sortformer,medennikov2025streamingsortformer,medennikov2026nemotron3diar} with ASR or Speech-LLM decoders~\citep{radford2023whisper,bain2023whisperx,wang2024diarizationlm}. Recent modular designs tighten this coupling through diarization-conditioned target-speaker decoders such as DiCoW~\citep{polok2026dicow,polok2026sedicow} and Pandemonium~\citep{polok2026pandemonium}, dual-branch pipelines such as Nemotron-3.5-Transcribe~\citep{medennikov2026nemotron3diar}, and hybrid speaker-tracking Speech-LLMs such as G-STAR~\citep{peng2026gstar}. While modular pipelines naturally support long-form audio processing, separating speaker tracking from lexical decoding can limit joint optimization, and fixed-slot front-ends often miss speech under heavy overlap. The second paradigm comprises \textbf{unified end-to-end Speech-LLMs}~\citep{peng2026speechllm_survey}. Extending Serialized Output Training~\citep{kanda2020serialized,kanda2021saasr,kanda2022tsot}, open-weight models such as MOSS-Transcribe-Diarize~\citep{moss2026transcribe}, VibeVoice-ASR~\citep{vibevoice2026asr}, and recent multi-speaker Speech-LLMs~\citep{huo2026tagspeech,lin2026speakerreasoner,mu2026diascriber,aronowitz2026saasr,zheng2026balancing}, alongside commercial multimodal APIs (GPT-6.3 Astra, Gemini 4 Neon, Qwen3.1-ASR-Flash, and Qwen3.8-Omni-Flash), predict timestamped speaker-attributed transcripts directly from audio.

Although unified Speech-LLMs avoid modular error propagation, current end-to-end systems still face two major challenges. The first is \textbf{overlap avoidance}, an implicit reward-hacking behavior under standard SA-ASR objectives. Because simultaneous speech covers a smaller fraction of meeting time than single-speaker speech, dropping or serializing secondary speakers keeps false alarms low and preserves competitive aggregate \texttt{DER} and \texttt{cpWER}, while quietly discarding overlapping turns (analyzed in Section~\ref{sec:metrics} and Section~\ref{sec:res_3suite}). The second is \textbf{short-to-long temporal drift}. Without explicit time anchors, end-to-end models trained on short utterances accumulate growing timestamp errors as recording duration increases from under a minute to ten minutes or longer, driving up \texttt{DER} and time-constrained error on multi-minute sessions (Sections~\ref{sec:res_3suite}, \ref{sec:res_notsofar}, and~\ref{sec:ablation_temporal}).

To overcome these bottlenecks, we develop \textbf{dots.scribe}, a unified end-to-end bilingual SA-ASR model coupling a 0.65B audio tower with a 30B-parameter (3B active) MoE language model initialized from Qwen3-Omni-30B-A3B-Instruct~\citep{qwen2025omni}. Our main contributions are summarized below:
\begin{itemize}[leftmargin=1.5em]
    \item \textbf{Unified Open-Weight Bilingual SA-ASR Models}: We release \textbf{dots.scribe}, a unified end-to-end English and Chinese SA-ASR model combining a 0.65B audio tower with a 30B-parameter (3B active) MoE language model, along with its inference code. Operating without external clustering or sliding windows, \textbf{dots.scribe} achieves leading joint transcription, diarization, and overlap recall across short clips and multi-speaker recordings of about 10 minutes, while extending cleanly to official blind far-field rooms (CHiME-8 NOTSOFAR-1), 18 open-domain scenarios, and single-speaker ASR (0.35\% overall false speaker-split rate and zero length-limit truncations). We also release a lightweight companion model, \textbf{dots.scribe-mini} (1.7B dense language model; $\sim$2.35B total parameters, 4.70 GB in BF16), supporting compact single-GPU and CPU deployment with near-flagship diarization (6.26\% 6-split macro DER) and 93.02\% sustained overlap recall on NOTSOFAR-1.
    \item \textbf{Temporal Grounding and Post-Training Design}: Interleaved 2-second decimal timestamps ground local segment boundaries and reduce timestamp drift on recordings of about 10 minutes without expanding the pretrained vocabulary. For reinforcement post-training over a 64K token context, we freeze the audio tower and optimize the MoE language model with \textbf{GSPO-token}, stabilized by Rollout Routing Replay (R3) and IcePOP truncated importance correction. This recipe jointly aligns transcription, speaker attribution, temporal consistency, and structured JSON generation.
    \item \textbf{Unified Evaluation Protocol and Overlap Metrics}: We show that inconsistent single-speaker pause conventions can invert diarization rankings across public corpora. To enable fair comparison, we establish a 600 ms single-speaker pause convention and release paired short and long splits, aligned annotations, and evaluation scripts. We also pair standard transcription and diarization metrics with frame-level overlap F1 (\texttt{ovF1}) and Sustained Overlap Recall (\texttt{SOR@0.6s}) to evaluate overlapping speech directly.
\end{itemize}

% ==============================================================================
\section{dots.scribe}
\label{sec:model}
% ==============================================================================

\subsection{Architecture}
\label{sec:arch}

\begin{figure}[!ht]
\centering
\includegraphics[width=0.95\textwidth]{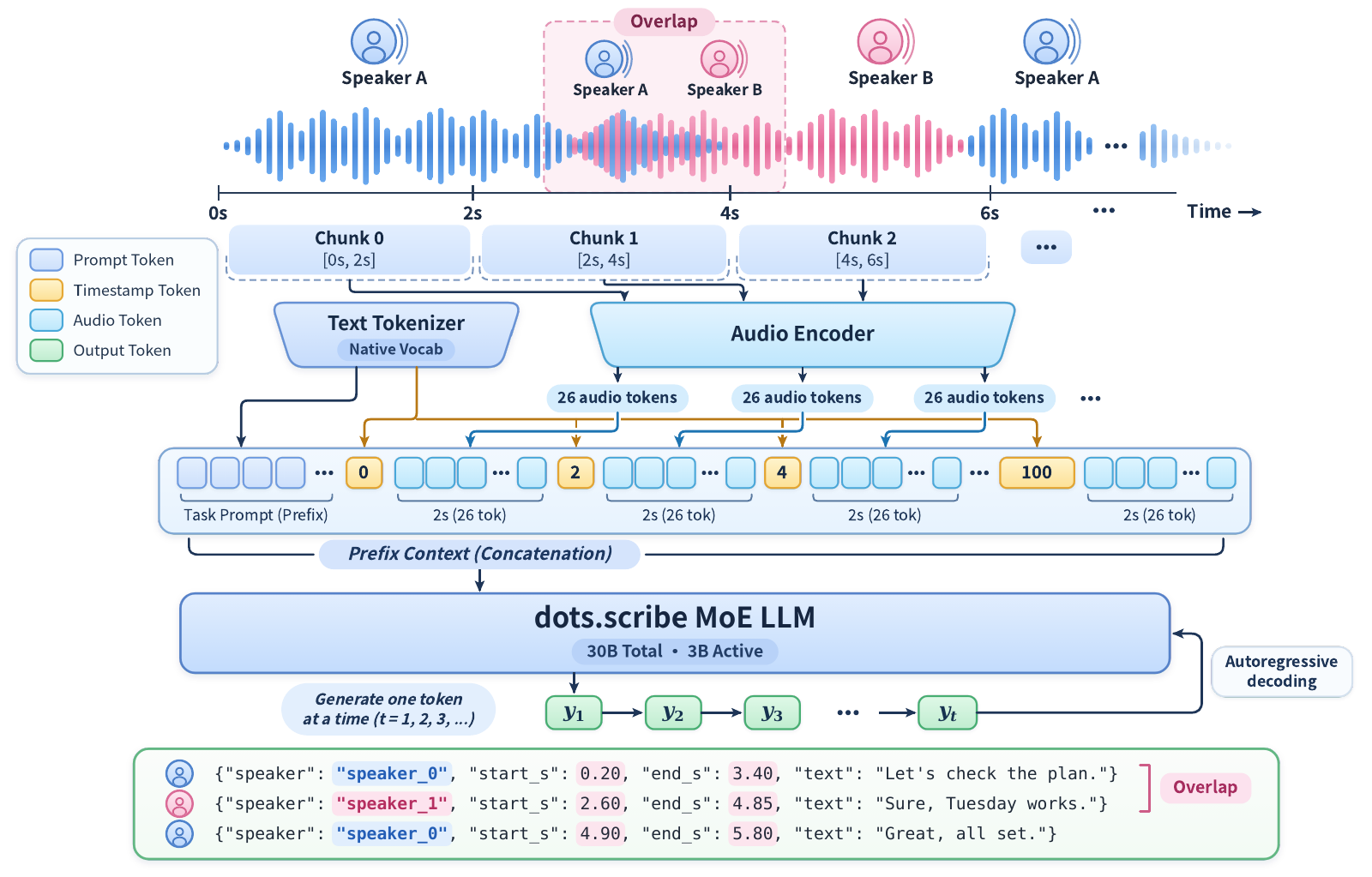}
\caption{Architecture of \textbf{dots.scribe}. Following the task prompt prefix, 16 kHz multi-speaker audio (primarily 2--8 speakers, extrapolating to an estimated 25--30 min in a single pass) is processed by the 0.65B audio tower into 2-second chunks of 26 audio tokens interleaved with native decimal timestamp tokens (\texttt{"0"}, \texttt{"2"}, \texttt{"4"}, \dots, \texttt{"100"}, \dots) before causal 30B (3B active) MoE decoding into structured multi-speaker JSON with overlapping turns.}
\label{fig:arch}
\end{figure}

As illustrated in Figure~\ref{fig:arch}, \textbf{dots.scribe} is a unified end-to-end multimodal model that maps single-channel 16 kHz conversational audio directly into a structured, timestamped, speaker-attributed transcript without external VAD, speaker clustering, or speech separation modules. The model is initialized from Qwen3-Omni-30B-A3B-Instruct~\citep{qwen2025omni}, coupling a \textbf{0.65B Transformer-based audio tower (AuT)} (audio encoder and multimodal projector) with a \textbf{30B-parameter (3B active) Mixture-of-Experts (MoE) language model}, while keeping the unused vision tower frozen. Table~\ref{tab:model_specs} summarizes the core architectural and system specifications.

Given a 16 kHz audio stream and a fixed task instruction prompt $\mathbf{p}$ (Appendix~\ref{app:prompt_schema}), the acoustic front-end extracts 100 Hz 128-bin log-Mel features and downsamples each complete 1-second span into $13$ projected audio embeddings $\mathbf{A} = (\mathbf{a}_1, \dots, \mathbf{a}_T) \in \mathbb{R}^{T \times d}$, where $T$ is determined analytically from valid Mel frames without tail padding. Conditioned on the prompt prefix and the temporally aligned acoustic stream $\tilde{\mathbf{H}}(\mathbf{A})$, the MoE language model autoregressively generates a single schema-valid JSON object containing the predicted speaker count and a chronologically ordered list of segments \texttt{\{speaker, start\_s, end\_s, text\}}. Speakers are indexed consistently by first-appearance order (\texttt{speaker\_0}, \texttt{speaker\_1}, \dots) with timestamps at 0.01 s resolution. Because concurrent speech is emitted directly as separate JSON entries whose intervals \texttt{[start\_s, end\_s]} overlap, \textbf{dots.scribe} resolves simultaneous turns end-to-end without fixed speaker-slot ceilings or auxiliary separation heads. The same checkpoint also supports plain-text single-speaker transcription via a standard ASR prompt (Section~\ref{sec:single_spk}).

\begin{table}[!ht]
\centering
\caption{Architectural and system specifications of \textbf{dots.scribe (30B-A3B)} and its lightweight variant \textbf{dots.scribe-mini (1.7B)}.}
\label{tab:model_specs}
\footnotesize
\setlength{\tabcolsep}{5pt}
\renewcommand{\arraystretch}{1.15}
\begin{tabular}{@{}l>{\raggedright\arraybackslash}p{0.37\textwidth}>{\raggedright\arraybackslash}p{0.37\textwidth}@{}}
\toprule
\textbf{Component} & \textbf{dots.scribe (30B-A3B)} & \textbf{dots.scribe-mini (1.7B)} \\
\midrule
Audio Front-End & \multicolumn{2}{>{\raggedright\arraybackslash}p{0.76\textwidth}}{16 kHz mono waveform $\to$ 128-bin log-Mel filterbank (100 Hz)} \\
Audio Tower (AuT) & 0.65B (32 Transformer layers, $d{=}1280$, 20 heads, FFN 5120); $100\text{ Hz} \to 13\text{ Hz}$ (26 tok / 2 s) & 24 Transformer layers ($d{=}1024$, 16 heads, FFN 4096, out 2048); $100\text{ Hz} \to 13\text{ Hz}$ (26 tok / 2 s) \\
Language Model & 30B total / 3B active MoE (Qwen3-Omni-30B-A3B-Instruct; 48L, $d{=}2048$, GQA 32Q/4KV, 128E top-8) & 1.7B dense (Qwen3-ASR-1.7B; 28L, $d{=}2048$, GQA 16Q/8KV); $\sim$2.35B total params (4.70 GB BF16) \\
Temporal Alignment & Interleaved decimal seconds every 2 s; 0 vocab exp.\ ($V{=}152{,}064$) & Same 2 s interleaved decimal seconds; 0 vocab exp.\ ($V{=}151{,}936$) \\
Context \& Scope & 64K tokens ($65{,}536$); EN \& ZH; primarily 2--8 speakers & 80K tokens ($81{,}920$); EN \& ZH; primarily 2--8 speakers \\
Input Duration & Single-pass; $\sim$25--30 min ceiling (20 min server default) & Single-pass; 20 min recommended, up to 40 min via offline vLLM \\
Output Interface & \multicolumn{2}{>{\raggedright\arraybackslash}p{0.76\textwidth}}{Strict JSON (\texttt{speaker\_count}, \texttt{segments} at 0.01 s resolution with native overlap); plain-text ASR also supported on 30B} \\
Serving / Runtime & Single GPU (BF16 or FP8 via vLLM) or HF Transformers & Offline vLLM (BF16 + XGrammar + AntiRep) or local CUDA / CPU \\
\bottomrule
\end{tabular}
\end{table}

Unlike chunk-wise pipelines that stream unbounded audio window by window, \textbf{dots.scribe} performs single-pass full-context inference within a finite 64K token context. Because the 64K context must hold both the audio input (13 audio tokens per second plus timestamp markers) and the generated transcript, a single pass is bounded in practice to an estimated 25--30 minutes. In exchange, full-context inference offers tight cross-turn context modeling and strong end-to-end resolution of overlapping speech. To handle arbitrarily long or hour-scale recordings, our GitHub repository\footnote{\url{https://github.com/studio-dots-ai/dots.scribe}} provides an optional reference pipeline that runs \textbf{dots.scribe} over pause-aligned chunks and reconciles speaker identities globally via WeSpeaker embeddings~\citep{wang2023wespeaker} and PLDA-VBx clustering~\citep{landini2022vbx}.

\subsection{Interleaved Decimal Temporal Alignment}
\label{sec:temporal}

Accurate long-form timestamp prediction requires anchoring acoustic frames to an explicit time axis without perturbing pretrained multimodal representations. We adopt \textbf{interleaved decimal timestamps}, inserting bare ASCII second markers (\texttt{"0"}, \texttt{"2"}, \texttt{"4"}, \dots) before every non-empty 2-second audio chunk $\mathbf{A}^{(m)}$ ($26$ projected audio tokens per complete chunk):
\begin{equation}
\tilde{\mathbf{H}}(\mathbf{A}) = \bigoplus_{m=0}^{M-1} \Big[\,\mathbf{E}\big(\mathrm{tok}(2m)\big)\; ;\; \mathbf{A}^{(m)}\,\Big], \qquad M = \left\lceil \frac{T}{26} \right\rceil,
\label{eq:c2_interleave}
\end{equation}
where $\mathrm{tok}(2m)$ tokenizes the decimal integer string with \texttt{add\_special\_tokens=False} and $\mathbf{E}(\cdot)$ indexes the backbone's native pretrained token embedding matrix. Markers reset to $0\text{ s}$ for each recording and remain strictly input-only (masked from the training loss), while timestamps inside the target JSON are supervised output tokens.

Compared with unmarked rotary positional embeddings~\citep{su2024roformer} and learned special tick tokens (ablated in Section~\ref{sec:ablation_temporal}), interleaved decimal timestamps offer two practical advantages. First, composing second indices from native decimal digits provides an explicit absolute time reference across arbitrary positions within the context window, avoiding implicit tick counting or fixed timestamp vocabularies. Second, reusing pretrained digit embeddings leaves the original vocabulary ($V = 152{,}064$) and output LM head untouched, preserving short-clip representation quality and drop-in serving compatibility.

\subsection{Synthetic Multi-Party Data Generation}
\label{sec:synthetic_data}

\begin{figure}[!t]
\centering
\includegraphics[width=\textwidth]{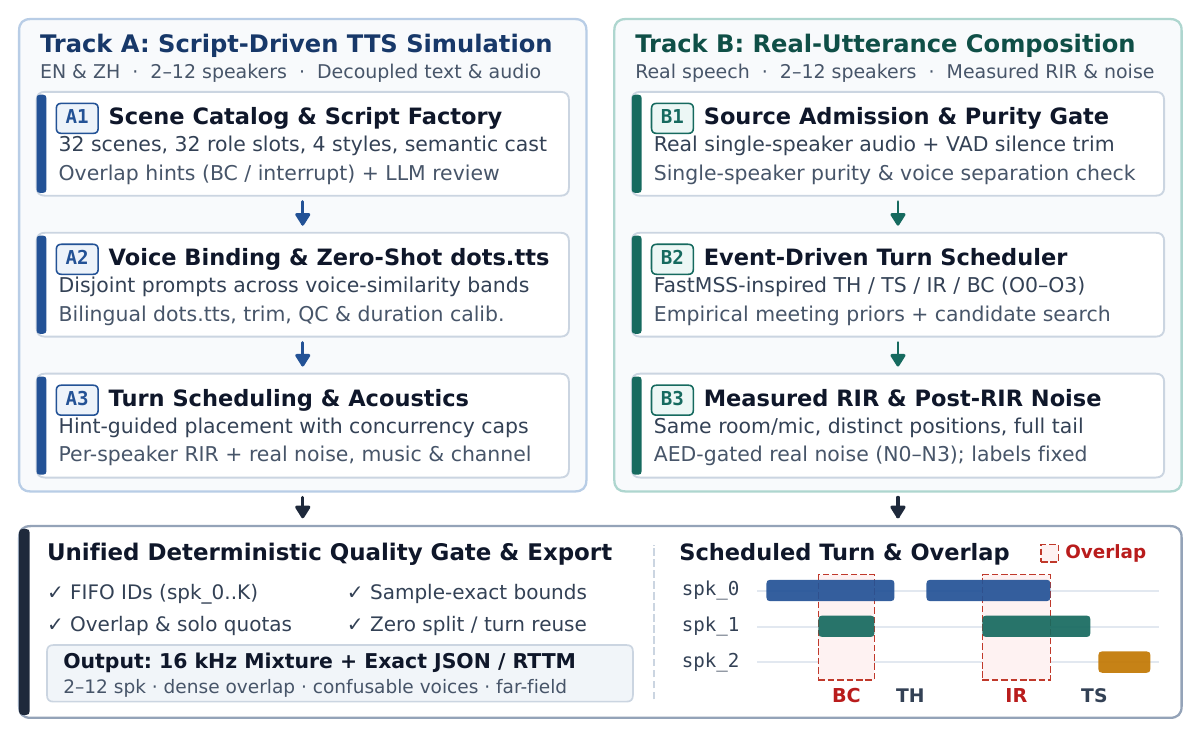}
\caption{Dual-track synthetic multi-party data pipeline for \textbf{dots.scribe}. \textbf{Track A} decouples structured LLM dialogue script production from zero-shot bilingual \texttt{dots.tts} realization across 32 scenarios and 2--12 speakers. \textbf{Track B} composes purity-gated real single-speaker utterances using an event-driven turn-taking scheduler (\texttt{TH}/\texttt{TS}/\texttt{IR}/\texttt{BC}) with measured multi-position RIRs and verified real background noise. Both tracks pass a shared deterministic quality gate before exporting 16 kHz mixtures and sample-exact JSON/RTTM annotations.}
\label{fig:synthetic_data}
\end{figure}

Real human-annotated meeting corpora remain scarce in several challenging regimes, including large groups of up to 12 participants, dense overlapping speech, acoustically confusable voices, and reverberant or noisy rooms. To cover these regimes with sample-exact speaker and timestamp supervision, we construct a dual-track synthetic data pipeline illustrated in Figure~\ref{fig:synthetic_data}.

\paragraph{Track A: Script-Driven Multi-Speaker TTS Simulation.}
To generate semantically coherent bilingual conversations across diverse scenarios, we decouple text-side script production from GPU-side audio synthesis via an immutable dialogue pool. Script planning samples from 32 conversational scenes (covering meetings, service dialogues, phone calls, and operational briefings), 32 neutral role slots per scene, and 4 independent speaking styles across 2--12 speakers. An LLM builds a structured semantic cast with role goals, authority, and a causal event ledger, drafts multi-turn dialogues annotated with explicit overlap hints (\texttt{none}, \texttt{backchannel}, or \texttt{interrupt}), and runs an independent semantic consistency review before freezing each script. During audio realization, each logical role is bound to a speaker-disjoint real reference voice sampled across calibrated speaker-embedding similarity bands so that timbre difficulty is explicitly controlled. Utterances are synthesized via zero-shot bilingual \textbf{dots.tts}~\citep{dots2026tts}, edge-trimmed to sample-exact speech bounds, quality-checked, duration-calibrated, and placed on the timeline according to overlap hints and concurrency caps. Each dry speaker track is then convolved with a distinct source-to-microphone room impulse response (RIR) and optionally mixed with real background noise, music, and channel effects.

\paragraph{Track B: Real-Utterance Concatenation and Composition.}
To complement TTS speech with natural real-world acoustics and speaking rhythms, our second track composes multi-party sessions directly from real single-speaker utterances. Source audio first passes an automated admission gate combining VAD silence trimming, single-speaker purity checks, and speaker-embedding distinguishability verification so each selected speaker contributes clean re-entering turns without manual multi-speaker labeling. Inspired by FastMSS~\citep{polok2026fastmss}, an event-driven turn-taking scheduler then composes 2--12 speaker timelines across controllable overlap tiers (\texttt{O0}--\texttt{O3}) using four transition states: Turn Hold (\texttt{TH}), Turn Switch (\texttt{TS}), Interruption (\texttt{IR}), and Backchannel (\texttt{BC}). Inter-turn gaps, interruption overlaps, and continuation probabilities are drawn from empirical real-meeting transition priors, followed by multi-candidate search to meet target overlap ratios, per-speaker solo context, pair-dispersed overlap, and sparse three-speaker concurrency bounds. For spatial realism, each speaker is bound to a distinct measured position RIR from the same room and microphone channel with full reverberation tails preserved. Continuous real non-speech background noise, extracted from native non-speech regions and speech-separation residuals and gated by audio event detection against speech or music leakage, is then optionally mixed post-RIR across controlled SNR tiers (\texttt{N0}--\texttt{N3}) without altering gold timestamps.

\paragraph{Unified Deterministic Release Gate.}
Every session from both tracks must pass a deterministic gate verifying FIFO speaker ordering (\texttt{speaker\_0} through \texttt{speaker\_K}), exact sample-level boundaries, overlap and minimum solo-activity quotas, signal integrity, and strict split isolation with zero utterance reuse before export into 16 kHz mixtures and schema-valid JSON/RTTM annotations.

\subsection{Data Composition and Two-Stage Training}
\label{sec:data_training}

\paragraph{Training Data and Annotation Provenance.}
To combine broad single-speaker recognition accuracy with robust multi-party diarization and overlap resolution across English and Chinese, our data pipeline spans three complementary sources:
\begin{itemize}[leftmargin=1.5em]
    \item \textbf{Large-Scale Bilingual Speech Corpus}: We incorporate a large-scale corpus of diverse English and Chinese speech data (without manual human transcription), preserving broad acoustic domain coverage, lexical robustness, and single-speaker recognition accuracy.
    \item \textbf{Public Multi-Speaker Corpora (Sole Human-Annotated Source)}: Official training partitions (\texttt{train} / \texttt{train\_set} splits only) of commercially permissible open-source multi-speaker benchmarks, including AMI~\citep{carletta2006ami}, AliMeeting~\citep{yu2022m2met}, AISHELL-4~\citep{fu2021aishell4}, DiPCo~\citep{vansegbroeck2020dipco}, and the NOTSOFAR-1 training split~\citep{vinnikov2024notsofar}. Across our entire training pipeline, \textbf{only these public open-source partitions rely on manual human gold annotation}.
    \item \textbf{Synthetic and Curated Multi-Party Conversational Data}: We augment training with the dual-track synthetic multi-party conversations described in Section~\ref{sec:synthetic_data} alongside automatically curated bilingual multi-party recordings spanning durations up to 22 minutes, scaling speaker diversity, heavy overlap, and long-horizon conversational structure without costly manual annotation.
\end{itemize}
\noindent\textbf{Train--Evaluation Isolation.} Strict decontamination is enforced across all stages. Only official training partitions enter training, and \textbf{zero recordings or speakers from any development (\texttt{dev}, \texttt{dev1}) or evaluation (\texttt{test}, \texttt{eval\_set}) split} are ever exposed during training.

\paragraph{Two-Stage Training Strategy.}
Both training stages operate under a unified 64K token context window with the vision branch frozen. Stage 1 SFT jointly updates the 0.65B audio tower and the 30B-A3B MoE language model, whereas Stage 2 RL freezes the audio tower and updates only the MoE language model:
\begin{enumerate}[leftmargin=1.5em]
    \item \textbf{Stage 1: Unified 64K-Context Supervised Fine-Tuning (SFT)}: Starting from Qwen3-Omni-30B-A3B-Instruct, we fine-tune in a single unified stage using sequence packing within the 64K context window with document-isolated attention masks and per-recording timestamp resets ($t = 0\text{ s}$). Given prompt $\mathbf{p}$, interleaved audio representation $\tilde{\mathbf{H}}(\mathbf{A})$, and target JSON tokens $\mathbf{y} = (y_1, \dots, y_N)$, we minimize masked causal cross-entropy strictly over assistant output positions $\mathcal{I}_{\text{ans}}$ (masking prompt, audio, and input timestamp tokens):
    \begin{equation}
    \mathcal{L}_{\text{SFT}}(\theta) = -\frac{1}{|\mathcal{I}_{\text{ans}}|} \sum_{j \in \mathcal{I}_{\text{ans}}} \log \pi_{\theta}\!\left(y_j \mid \mathbf{p},\, \tilde{\mathbf{H}}(\mathbf{A}),\, y_{<j}\right).
    \label{eq:sft_loss}
    \end{equation}
    \item \textbf{Stage 2: Reinforcement Post-Training (GSPO-token)}: While SFT establishes JSON adherence and local temporal grounding, token-level cross-entropy under-optimizes non-differentiable sequence criteria such as permutation-invariant speaker attribution, global timestamp consistency, and resistance to overlap avoidance. Building on group-relative and verifiable-reward RL~\citep{shao2024deepseekmath,zheng2025gspo,cai2026beyondmimicry,pan2026streamingrlvr}, we post-train the SFT checkpoint with the token-level variant of Group Sequence Policy Optimization (\textbf{GSPO-token})~\citep{zheng2025gspo}, augmented with an explicit KL penalty toward $\pi_{\text{ref}}$ and asymmetric clipping bounds $(\epsilon_{\text{low}}, \epsilon_{\text{high}})$ over online 64K-context rollouts. For each audio query $q = (\mathbf{p}, \tilde{\mathbf{H}}(\mathbf{A})) \sim \mathcal{D}$, we sample a group of $G$ candidate transcripts $\{o_i\}_{i=1}^{G} \sim \pi_{\theta_{\text{old}}}(\cdot \mid q)$ and optimize:
    \begin{equation}
    \begin{aligned}
    \mathcal{J}(\theta) =\;& \mathbb{E}_{q \sim \mathcal{D},\; \{o_i\}_{i=1}^{G} \sim \pi_{\theta_{\text{old}}}(\cdot \mid q)} \!\Bigg[
    \frac{1}{G}\sum_{i=1}^{G}\frac{1}{L_i}\sum_{t=1}^{|o_i|} \\
    &\qquad \min\!\Big(s_{i,t}(\theta)\hat{A}_{i,t},\; \operatorname{clip}\!\big(s_{i,t}(\theta),\, 1{-}\epsilon_{\text{low}},\, 1{+}\epsilon_{\text{high}}\big)\hat{A}_{i,t}\Big)\Bigg] \\
    &-\; \beta\,\mathbb{D}_{\text{KL}}\!\big(\pi_{\theta}\,\|\,\pi_{\text{ref}}\big),
    \end{aligned}
    \label{eq:gspo_obj}
    \end{equation}
    \begin{equation}
    s_{i,t}(\theta) = \operatorname{sg}\!\big[s_i(\theta)\big]\cdot\frac{\pi_{\theta}(o_{i,t} \mid q, o_{i,<t})}{\operatorname{sg}\!\big[\pi_{\theta}(o_{i,t} \mid q, o_{i,<t})\big]}, \qquad
    s_i(\theta) = \left(\frac{\pi_{\theta}(o_i \mid q)}{\pi_{\theta_{\text{old}}}(o_i \mid q)}\right)^{\!\frac{1}{|o_i|}}.
    \label{eq:gspo_ratio}
    \end{equation}
    This formulation retains the length-normalized sequence importance ratio $s_i(\theta)$ via the stop-gradient operator $\operatorname{sg}[\cdot]$ while allowing token-wise advantages $\hat{A}_{i,t}$, where $L_i$ denotes a per-sequence length normalizer and $\beta$ is the KL coefficient. Advantages are derived from verifiable sequence-level SA-ASR rewards covering schema validity, transcription accuracy, speaker attribution, and temporal alignment, among others. For sparse MoE stability, we additionally adopt Rollout Routing Replay (R3)~\citep{ma2025r3} and truncated importance correction (IcePOP)~\citep{ling2025icepop} between the rollout and training engines. Complete reward design, advantage construction, and data selection will be detailed in a forthcoming companion paper.
\end{enumerate}

\subsection{Lightweight Variant: dots.scribe-mini}
\label{sec:mini_model}

To extend end-to-end bilingual SA-ASR to compact and resource-constrained deployments, we additionally train and release \textbf{dots.scribe-mini}, initialized from Qwen3-ASR-1.7B~\citep{shi2026qwen3asr}. As summarized in Table~\ref{tab:model_specs}, \textbf{dots.scribe-mini} pairs a 24-layer Transformer audio encoder ($d{=}1024$, 16 heads, 13 Hz output rate) with a 28-layer 1.7B dense language model ($d{=}2048$, GQA 16Q/8KV), totaling approximately 2.35B parameters (4.70 GB in BF16) over an 81,920-token context window. It retains the exact same 2-second interleaved decimal temporal alignment (Eq.~\ref{eq:c2_interleave}, without vocabulary expansion), prompt specification, and overlap-preserving JSON contract as the flagship 30B model. Rather than training the compact model from scratch on multi-speaker labels alone, we first distill speaker-attributed transcription and overlap-handling capabilities from the 30B-A3B \textbf{dots.scribe} teacher into the 1.7B student backbone, and then post-train it with the same verifiable-reward \textbf{GSPO-token} reinforcement learning algorithm (Eqs.~\ref{eq:gspo_obj}--\ref{eq:gspo_ratio}) used for the 30B model (omitting MoE routing replay since the 1.7B backbone is dense).

\subsection{Inference and Deployment}
\label{sec:efficiency}

Because only 3B parameters are active per token in the 30B MoE language model and interleaved decimal timestamps require no vocabulary changes, \textbf{dots.scribe (30B)} deploys directly as a single-GPU vLLM~\citep{kwon2023vllm} server in BF16 (63.5 GB) or FP8 (34.5 GB) precision, as well as via standalone Hugging Face Transformers. The server uses deterministic greedy decoding with a 20-minute default per-request limit (within the 64K context ceiling of $\sim$25--30 minutes), built-in JSON/RTTM/SRT/VTT exporters, and the optional pause-aligned chunking and WeSpeaker/PLDA-VBx stitching pipeline for hour-scale recordings. For lightweight local deployment, \textbf{dots.scribe-mini} supports both single-GPU offline vLLM inference (BF16) and local Transformers inference on CUDA or CPU. Both Mini entry points enable \textbf{XGrammar} compact JSON schema constraints and a lightweight \textbf{AntiRep} repetition guard (penalizing text-field repetition loops and identical duplicate segments while leaving recurring JSON keys untouched) by default. Within Mini's 81,920-token context, we recommend 20-minute segments (22,000-token output budget), while offline vLLM automatically expands its encoder cache and output budget (44,000 tokens) to support up to 40 minutes in a single pass; in a separate BF16 check over 12 standard 31--40 minute meetings, all 12 finished without truncation and 11 matched the reference speaker count, with broader cross-domain 40-minute evaluation ongoing. Full serving launchers and scripts are documented in our open-source GitHub repository.

% ==============================================================================
\section{Evaluation Protocol and Metrics}
\label{sec:eval}
% ==============================================================================

\subsection{Evaluation Benchmarks}
\label{sec:benchmarks}

Reflecting the duration-sensitivity and heavy-overlap challenges outlined in Section~\ref{sec:intro}, and following reproducible speech evaluation principles~\citep{peng2026sureeval}, we evaluate all models under unified text-normalization and scoring pipelines across three complementary multi-speaker benchmark suites:

\begin{enumerate}[leftmargin=1.5em]
    \item \textbf{Bilingual Short/Long Meeting Benchmark}: Constructed from the official test partitions of three multi-party meeting corpora, \textbf{AMI} (English)~\citep{carletta2006ami}, \textbf{AliMeeting} (Chinese high-overlap)~\citep{yu2022m2met}, and \textbf{AISHELL-4} (Chinese conference meetings)~\citep{fu2021aishell4}, sharing zero recordings or speakers with training. The benchmark pairs short excerpts with continuous long-form sessions drawn from the same test recordings, both sharing a \textbf{12.85\% active-speech overlap ratio} (6,239 sustained overlap events $\ge 0.6\text{ s}$):
    \begin{itemize}[leftmargin=1.2em]
        \item \textbf{Short ($\le 60\text{ s}$)}: 2,163 clips totaling 31.5 hours, with 1--7 active speakers per clip (median 3), a mean duration of 52.4 s (median 56.1 s), and a language split of 72.2\% Chinese (737 AliMeeting; 824 AISHELL-4) and 27.8\% English (602 AMI).
        \item \textbf{Long ($\sim 10\text{ min}$)}: 196 continuous sessions totaling 32.0 hours, with 1--7 active speakers per session (median 4), a mean duration of 588.6 s ($\sim 9.8\text{ min}$, median $682.3\text{ s}$, up to $11.9\text{ min}$), and a language split of 71.4\% Chinese (60 AliMeeting; 80 AISHELL-4) and 28.6\% English (56 AMI).
    \end{itemize}
    The standardized Short and Long splits together with the pause-aligned reference annotations are released on Open-Bench as the \texttt{dots\_scribe\_eval\_short\_long} data collection\footnote{\url{https://www.open-bench.net/datasets}}, and the evaluation scripts are released alongside our code.
    \item \textbf{CHiME-8 NOTSOFAR-1 Distant Meeting Transcription Challenge (Official Blind Evaluation)}: To evaluate far-field generalization across unseen meeting rooms and unseen speakers, we evaluate on the official blind single-channel \texttt{eval\_set} of the CHiME-8 NOTSOFAR-1 Challenge~\citep{vinnikov2024notsofar}. This benchmark comprises \textbf{160 full-length sessions} (3--7 speakers per session, $\sim 6\text{ min}$ each, 9,482 sustained overlap events $\ge 0.6\text{ s}$). All sessions are scored in their unmodified full-length form using the official CHiME-8 Whisper English normalizer for direct comparability with published challenge results.
    \item \textbf{Bilingual Out-of-Domain (OOD) Conversational Test Set}: To evaluate generalization beyond structured office meetings, we curate a human-annotated open-domain test set that shares no source recordings with training. It comprises \textbf{133 conversational excerpts} from 109 real-world audio and video recordings, with a \textbf{mean duration of 141.1 s ($\sim 2.4\text{ min}$)} (median 79.0 s) and a balanced language split of \textbf{54.9\% Chinese} (73 clips) and \textbf{45.1\% English} (60 clips). Of these, 108 excerpts carry explicit tags spanning \textbf{18 open-domain scenarios} grouped into seven broad categories: interviews, podcasts, and field reporting (32 clips); public affairs, debates, and hearings (30); variety shows and ensemble dramas (19); social gaming and lifestyle vlogs (12); sports and esports commentary (7); stage comedy and live improv (5); and academic, classroom, and work discussions (3), while the remaining 25 excerpts without assigned scene tags form an eighth general open-domain group. Diarization is evaluated across all 133 clips under the unified 600 ms single-speaker pause convention (Section~\ref{sec:vad_protocol}), while transcription is scored on the 93 boundary-complete clips, using character-level CER for the 35 Chinese clips (after Simplified Chinese normalization) and word-level WER for the 58 English clips. Scoring takes the minimum edit distance over annotated equivalent spoken variants and marked non-speech spans, with a fixed reference denominator shared by all models.
\end{enumerate}
In addition, Section~\ref{sec:single_spk} checks single-speaker ASR regression and JSON format stability across 17,735 official utterances from LibriSpeech~\citep{panayotov2015librispeech} (\texttt{test-clean} and \texttt{test-other}), AISHELL-1~\citep{bu2017aishell1}, and AISHELL-2~\citep{du2018aishell2}.

\subsection{Evaluation Metrics}
\label{sec:metrics}

All public benchmark recordings are scored over full-duration UEM intervals using MeetEval v0.4.3~\citep{vonneumann2023meeteval}, with \textbf{all overlapping speech regions included}. The OOD test set uses the same metric definitions but its own scoring pipeline, which handles annotated spoken variants (Section~\ref{sec:benchmarks}).

\paragraph{Concatenated Minimum-Permutation and Time-Constrained Error (\texttt{cpWER/cpCER}, \texttt{tcpWER/tcpCER@5s} $\downarrow$).}
For each recording $r$, reference utterances are concatenated chronologically per speaker $s$ into $U^{(r)}_s$ (and predicted utterances into $\hat{U}^{(r)}_m$). Under optimal one-to-one speaker assignment $\pi^*$,
\begin{equation}
\mathrm{cpWER/cpCER} = \frac{\sum_{r} \min_{\pi} \sum_{s} \operatorname{EditDist}\!\big(\hat{U}^{(r)}_{\pi(s)},\, U^{(r)}_{s}\big)}{\sum_{r} \sum_{s} |U^{(r)}_{s}|}.
\label{eq:cpwer}
\end{equation}
To penalize timestamp drift alongside lexical and attribution errors on the public meeting benchmarks, we also report time-constrained minimum-permutation error (\textbf{\texttt{tcpWER@5s / tcpCER@5s}} $\downarrow$), where a predicted word can match a reference word only if its estimated time falls within the reference word interval extended by a 5-second collar on each side. English corpora (AMI and NOTSOFAR-1) use word-level Whisper English normalization~\citep{radford2023whisper}; Chinese corpora (AliMeeting and AISHELL-4) use character-level WeText ITN without punctuation. Modular diarization-conditioned decoders (such as SE-DiCoW~\citep{polok2026sedicow} and Nemotron-3.5-Transcribe) optimize lexical \texttt{cpWER} effectively inside detected speaker masks. However, their \texttt{tcpWER@5s} and overlap recall remain bounded whenever upstream diarization misses simultaneous speech or lacks word-level timestamps.

\paragraph{Diarization Error Rate (\texttt{DER@0.25s} $\downarrow$).}
Within each benchmark split, we compute corpus-pooled \texttt{DER@0.25s} by summing missed speech ($T_{\text{Miss}}$), false alarm speech ($T_{\text{FA}}$), and speaker confusion ($T_{\text{Conf}}$) across all recordings in that split with a $\pm 0.25\text{ s}$ collar (overlap included):
\begin{equation}
\mathrm{DER} = \frac{T_{\text{Miss}} + T_{\text{FA}} + T_{\text{Conf}}}{T_{\text{Scored}}}.
\label{eq:der}
\end{equation}
Multi-split summary scores (3-corpus and 6-split averages) report the unweighted macro average of these within-split pooled DER values so every corpus contributes equally regardless of recording length.

\paragraph{Dedicated Overlap Metrics: \texttt{ovF1} ($\uparrow$) and \texttt{SOR@0.6s} ($\uparrow$).}
Consistent with recent analyses of aggregate DER in crowded conversations~\citep{samarakoon2026beyondder}, we identify \textbf{overlap avoidance} as a common failure mode in unified Speech-LLMs. Because simultaneous speech typically accounts for $8\%$--$25\%$ of active meeting time, a model that drops secondary speakers during overlapping speech suppresses false alarms and can retain competitive \texttt{DER} and \texttt{cpWER} while failing on multi-party interruptions. We therefore report two dedicated overlap metrics:
\begin{itemize}[leftmargin=1.5em]
    \item \textbf{Frame-Level Overlap F1 (\texttt{ovF1} $\uparrow$)}: Let $\Omega$ and $\hat{\Omega}$ denote the time intervals where $\ge 2$ speakers are simultaneously active in the reference and prediction, respectively:
    \begin{equation}
    \mathrm{ovP} = \frac{|\hat{\Omega} \cap \Omega|}{|\hat{\Omega}|}, \qquad \mathrm{ovR} = \frac{|\hat{\Omega} \cap \Omega|}{|\Omega|}, \qquad \mathrm{ovF1} = \frac{2\,\mathrm{ovP}\cdot\mathrm{ovR}}{\mathrm{ovP} + \mathrm{ovR}}.
    \label{eq:ovf1}
    \end{equation}
    \item \textbf{Sustained Overlap Recall (\texttt{SOR@0.6s} $\uparrow$)}: Let $\mathcal{E}_{\ge 0.6}$ denote the set of contiguous reference overlap intervals lasting at least $0.6\text{ s}$ (6,239 events across the underlying AMI, AliMeeting, and AISHELL-4 test recordings; 9,482 events on NOTSOFAR-1 \texttt{eval\_set}). An event $e \in \mathcal{E}_{\ge 0.6}$ is counted as recalled when predicted multi-speaker overlap covers at least half of its duration:
    \begin{equation}
    \mathrm{SOR@0.6s} = \frac{1}{|\mathcal{E}_{\ge 0.6}|} \sum_{e \in \mathcal{E}_{\ge 0.6}} \mathbb{I}\!\left[\frac{|e \cap \hat{\Omega}|}{|e|} \ge 0.5\right].
    \label{eq:sor600}
    \end{equation}
    On public meeting benchmarks, the $0.6\text{ s}$ floor separates sustained multi-turn crosstalk from minor boundary jitter in legacy transcripts. On the finely annotated open-domain OOD test set (Section~\ref{sec:internal_ood}), where rapid backchannels and brief reactive interjections under $0.6\text{ s}$ are frequent across debates, comedy, and live commentary, we remove this duration floor and report all-event overlap recall (\texttt{SOR@0s}) under the identical $\ge 50\%$ coverage criterion across all positive-duration overlap events.
\end{itemize}

\subsection{Single-Speaker Pause Conventions and 600 ms VAD Normalization}
\label{sec:vad_protocol}

\begin{figure}[!t]
\centering
\includegraphics[width=\textwidth]{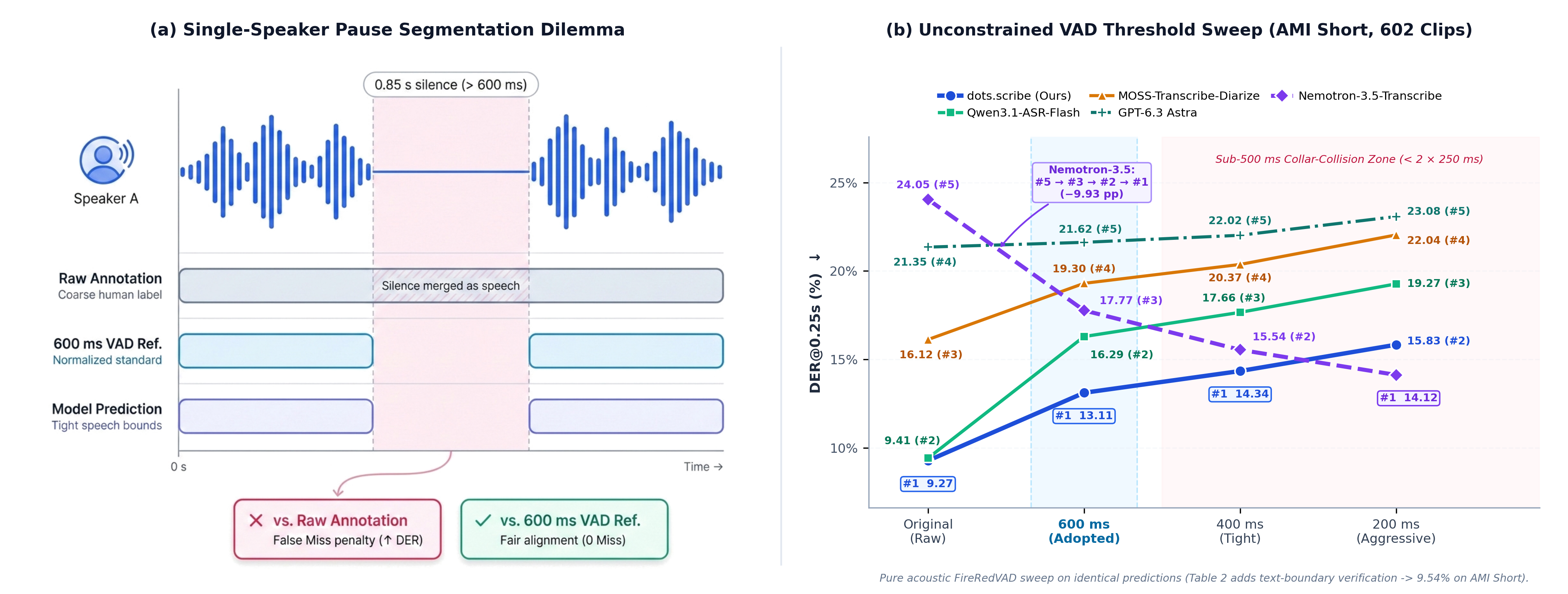}
\caption{Sensitivity of SA-ASR diarization rankings to single-speaker pause conventions. \textbf{(a)} Coarse manual transcripts often bridge turn-internal silences ($> 600\text{ ms}$) into continuous speech intervals, penalizing accurate pause detection as false missed speech. \textbf{(b)} Unconstrained acoustic FireRedVAD pause-threshold sweep on AMI Short (602 clips) using identical model predictions: tightening only the single-speaker reference pause split (\texttt{Original} $\to$ \texttt{600 ms} $\to$ \texttt{400 ms} $\to$ \texttt{200 ms}) moves Nemotron-3.5-Transcribe from fifth to first ($-9.93\text{ pp}$). Our frozen 600 ms pause convention (Table~\ref{tab:core_3suite}) adds conservative text-boundary verification on top of the 600 ms threshold, yielding 9.54\% DER@0.25s for \textbf{dots.scribe} on AMI Short while preserving rankings across raw and 600 ms references (Appendix~\ref{app:raw_vs_600}).}
\label{fig:vad_protocol}
\end{figure}

Because \texttt{DER@0.25s} (Eq.~\ref{eq:der}) scores active speech intervals directly whereas \texttt{cpWER/cpCER} (Eq.~\ref{eq:cpwer}) concatenates words per speaker, inconsistent \textbf{single-speaker pause segmentation standards} across public corpora primarily distort diarization scores~\citep{fernandes2026anuvani}. Legacy meeting transcripts were created primarily for word-level readability, so annotators frequently bridged long internal silences into single uninterrupted turns (Figure~\ref{fig:vad_protocol}a), an annotation artifact also documented in Sortformer and Nemotron diarization studies~\citep{park2025sortformer,medennikov2025streamingsortformer,medennikov2026nemotron3diar}. Figure~\ref{fig:vad_protocol}b illustrates this sensitivity on AMI Short using identical model outputs. Varying only the single-speaker VAD split threshold from \texttt{Original} to \texttt{200 ms} moves Nemotron-3.5-Transcribe from fifth place (24.05\%) to first place (14.12\%) while inflating false-alarm penalties on utterance-level Speech-LLMs. Without a well-motivated pause convention, reported DER differences can reflect corpus-specific silence-merging habits rather than actual speaker attribution quality.

We ground our choice of a \textbf{600 ms} single-speaker pause threshold in three converging principles from speech prosody, evaluation geometry, and empirical stability:
\begin{enumerate}[leftmargin=1.5em]
    \item \textbf{Psycholinguistic and Prosodic Turn-Internal Boundaries}: Multilingual acoustic-phonetic analyses show that silent pauses follow a trimodal distribution separating brief articulatory gaps ($< 200\text{ ms}$, such as stop closures) from medium clause-boundary pauses centered around $500$--$600\text{ ms}$~\citep{campione2002silent}. Conversational turn-taking research further establishes $\sim 600\text{ ms}$ as the human speech-planning latency required to initiate a new prosodic speech act~\citep{heldner2010pauses,levinson2015timing}. Silences below $400\text{ ms}$ routinely occur mid-phrase during breath groups and lexical retrieval, whereas silences exceeding $600\text{ ms}$ mark genuine cessation of active vocalization.
    \item \textbf{Forgiveness-Collar Overlap under $\pm 0.25\text{ s}$ DER}: Standard \texttt{DER@0.25s} (Eq.~\ref{eq:der}) applies a $250\text{ ms}$ forgiveness collar on both sides of every reference boundary ($500\text{ ms}$ combined). Under any pause split narrower than $500\text{ ms}$ (such as $200\text{ ms}$ or $400\text{ ms}$), adjacent segment collars overlap across the silence gap. This masks the entire pause from scoring and shrinks the scored denominator $T_{\text{Scored}}$. Setting the threshold at \textbf{600 ms} is the tightest clean choice strictly above $2 \times 250\text{ ms}$.
    \item \textbf{Fairness Verified Against Unmodified Raw Annotations}: In our frozen Short/Long meeting release, we apply FireRedVAD~\citep{xu2026fireredasr2s} strictly inside isolated single-speaker spans with conservative text-boundary verification so low-energy trailing syllables are never clipped. This procedure repairs 1,180 verified single-speaker silence spans ($\sim 18.4\text{ min}$ total) while leaving all \textbf{overlapping speech intervals}, audio waveforms, and reference transcripts untouched. Appendix~\ref{app:raw_vs_600} (Table~\ref{tab:app_raw_vs_600}) compares unmodified \texttt{Original Raw} and 600 ms normalized scoring across all six splits. \textbf{dots.scribe} already ranks first on \texttt{Original Raw} (6.01\% macro DER vs.\ 9.27\% for MOSS-Transcribe-Diarize and 12.86\% for Nemotron-3.5-Transcribe), and the 600 ms normalization slightly lowers Nemotron-3.5-Transcribe's error ($-0.28\text{ pp}$) while raising the DER of \textbf{dots.scribe} by $+0.27\text{ pp}$, mainly through boundary false alarms ($1.24\% \to 1.66\%$ FA). CHiME-8 NOTSOFAR-1 is evaluated against its unmodified official reference, while the OOD test set applies the same 600 ms convention by merging same-speaker gaps shorter than 600 ms (with unmerged raw DER also reported in Table~\ref{tab:internal_ood}).
\end{enumerate}

% ==============================================================================
\section{Experimental Results and Analysis}
\label{sec:experiments}
% ==============================================================================

Except for the pre-RL \texttt{dots.scribe (Full SFT)} reference rows in Table~\ref{tab:core_3suite}, all flagship \textbf{dots.scribe (30B)} results across Tables~\ref{tab:core_3suite}--\ref{tab:single_spk} and Figures~\ref{fig:hero}, \ref{fig:vad_protocol}--\ref{fig:notsofar_frontier} come from a \textbf{single checkpoint} evaluated end-to-end without sliding windows across all 2,519 public multi-speaker meeting recordings (2,163 Short, 196 Long, and 160 official blind NOTSOFAR-1 sessions) as well as 133 out-of-domain conversational excerpts (BF16 weights on public benchmarks; FP8 release on the OOD test set). Our lightweight companion \textbf{dots.scribe-mini (1.7B)} is evaluated across all 2,519 public meeting recordings (Tables~\ref{tab:core_3suite}--\ref{tab:notsofar_eval}) in BF16 via offline vLLM with default XGrammar and AntiRep decoding. Under the identical scoring pipeline, we evaluate six external baselines spanning modular, specialized Speech-LLM, and commercial multimodal paradigms: Qwen3.8-Omni-Flash (evaluated across all Short, Long, and NOTSOFAR-1 recordings using its official XML-tagged SA-ASR prompt with \texttt{enable\_thinking=True}, \texttt{reasoning\_effort="xhigh"}, and lossless FLAC encoding on long-form sessions), Nemotron-3.5-Transcribe~\citep{park2025sortformer,medennikov2026nemotron3diar}, Gemini 4 Neon (\texttt{gemini-4-neon}, evaluated single-pass with medium thinking effort and a 65,536-token output budget), GPT-6.3 Astra (direct single-pass multimodal API call without external tools), Qwen3.1-ASR-Flash\footnote{Throughout this report, Qwen3.1-ASR-Flash refers to the deployed diarization-enabled flash API of the Qwen3-ASR model family~\citep{shi2026qwen3asr}.}, and MOSS-Transcribe-Diarize~\citep{moss2026transcribe}.

\subsection{Bilingual Meeting Benchmark: Short vs.\ Long Splits}
\label{sec:res_3suite}

\begin{table}[t]
\centering
\caption{Per-dataset and macro-average comparison across the Short ($\le 60\text{ s}$, 2,163 clips) and Long ($\sim 10\text{ min}$, 196 sessions) splits of AMI, AliMeeting, and AISHELL-4 under the unified 600 ms pause convention. Each cell reports \texttt{cp} (\texttt{cpWER/cpCER} $\downarrow$) / \texttt{tcp} (\texttt{tcpWER/tcpCER@5s} $\downarrow$) / \texttt{DER} (\texttt{DER@0.25s} $\downarrow$) / \texttt{ovF1} ($\uparrow$) / \texttt{SOR} (\texttt{SOR@0.6s} $\uparrow$) in \%. $^*$Nemotron-3.5-Transcribe is scored on its unified CTC-backfilled timestamped output so \texttt{cp} and \texttt{tcp} share consistent segment timestamps; its untimed raw LLM-head \texttt{cpWER/cpCER} is 11.93\% / 29.41\% / 29.95\% (23.76\% macro) on Short and 11.46\% / 52.76\% / 39.07\% (34.43\% macro) on Long. Qwen3.1-ASR-Flash is omitted from Long because its 300 s API cap excludes 169/196 sessions. Qwen3.8-Omni-Flash uses its official XML SA-ASR prompt with \texttt{enable\_thinking=True} (\texttt{xhigh}) and lossless FLAC on Long; \textbf{dots.scribe-mini} uses BF16 offline vLLM with XGrammar and AntiRep.}
\label{tab:core_3suite}
\small
\setlength{\tabcolsep}{2.3pt}
\resizebox{\textwidth}{!}{%
\begin{tabular}{llcccccccc}
\toprule
\multirow{2}{*}{\textbf{Split}} & \multirow{2}{*}{\textbf{Model}} & \textbf{AMI (EN)} & \textbf{AliMeeting (ZH)} & \textbf{AISHELL-4 (ZH)} & \multicolumn{5}{c}{\textbf{3-Corpus Macro Average}} \\
\cmidrule(lr){3-3}\cmidrule(lr){4-4}\cmidrule(lr){5-5}\cmidrule(lr){6-10}
& & cp / tcp / DER / ovF1 / SOR & cp / tcp / DER / ovF1 / SOR & cp / tcp / DER / ovF1 / SOR & cp $\downarrow$ & tcp $\downarrow$ & DER $\downarrow$ & ovF1 $\uparrow$ & SOR $\uparrow$ \\
\midrule
\multirow{9}{*}{\textbf{Short}}
& Nemotron-3.5-Transcribe$^*$ & 16.48 / 16.95 / 23.11 / 62.55 / 49.15 & 32.91 / 33.75 / 10.36 / 76.60 / 74.37 & 27.04 / 27.67 / \textbf{4.09} / 64.61 / 68.09 & 25.48 & 26.12 & 12.52 & 67.92 & 63.87 \\
& Qwen3.8-Omni-Flash & 19.41 / 20.53 / 24.46 / 5.07 / 3.15 & 24.87 / 25.34 / 11.55 / 71.83 / 66.64 & 14.56 / 14.75 / 5.34 / 59.07 / 56.53 & 19.61 & 20.21 & 13.78 & 45.32 & 42.11 \\
& Gemini 4 Neon & 15.10 / 15.39 / 20.68 / 37.00 / 24.79 & 23.22 / 24.09 / 19.91 / 42.74 / 25.97 & 16.47 / 16.76 / 11.31 / 37.85 / 26.22 & 18.26 & 18.75 & 17.30 & 39.20 & 25.66 \\
& GPT-6.3 Astra & 15.36 / 15.60 / 21.31 / 30.47 / 17.09 & 22.45 / 22.76 / 16.70 / 34.79 / 18.61 & 15.94 / 16.13 / 12.83 / 31.49 / 16.11 & 17.92 & 18.16 & 16.95 & 32.25 & 17.27 \\
& Qwen3.1-ASR-Flash & 15.49 / 16.08 / 10.03 / 77.58 / 76.61 & 17.89 / 18.26 / 7.06 / 82.79 / 80.90 & 14.56 / 14.75 / 4.78 / 64.87 / 70.06 & 15.98 & 16.36 & 7.29 & 75.08 & 75.86 \\
& MOSS-Transcribe-Diarize & 15.46 / 15.69 / 16.39 / 38.72 / 27.58 & \textbf{17.23} / \textbf{17.48} / 6.42 / 83.00 / 83.23 & 14.68 / 14.84 / 5.67 / 65.40 / 71.58 & 15.79 & 16.00 & 9.49 & 62.37 & 60.80 \\
& dots.scribe (Full SFT) & 17.49 / 17.82 / 17.57 / 36.25 / 24.55 & 20.37 / 20.58 / 9.14 / 76.15 / 73.82 & 15.22 / 15.37 / 5.80 / 64.80 / 72.04 & 17.69 & 17.92 & 10.84 & 59.07 & 56.80 \\
& \textbf{dots.scribe-mini (Ours)} & \textbf{13.27} / \textbf{13.59} / \textbf{8.61} / \textbf{81.02} / \textbf{83.64} & 17.84 / 18.08 / \textbf{5.40} / 85.33 / 87.20 & 15.03 / 15.18 / 4.88 / 65.88 / 81.46 & 15.38 & 15.62 & \textbf{6.30} & \textbf{77.41} & 84.10 \\
& \textbf{dots.scribe (Ours)} & 13.50 / 13.70 / 9.54 / 73.95 / 80.18 & 17.43 / 17.67 / 5.50 / \textbf{85.70} / \textbf{89.03} & \textbf{13.85} / \textbf{14.01} / 4.54 / \textbf{68.58} / \textbf{83.97} & \textbf{14.93} & \textbf{15.13} & 6.53 & 76.08 & \textbf{84.39} \\
\midrule
\multirow{8}{*}{\textbf{Long}}
& Nemotron-3.5-Transcribe$^*$ & 16.14 / 17.22 / 22.98 / 62.79 / 48.73 & 60.69 / 61.23 / 9.93 / 77.22 / 75.16 & 60.34 / 62.05 / 5.00 / 64.05 / 65.20 & 45.72 & 46.83 & 12.64 & 68.02 & 63.03 \\
& Gemini 4 Neon & 15.42 / 73.06 / 49.82 / 16.27 / 8.42 & 23.96 / 101.32 / 58.10 / 17.70 / 7.64 & 18.86 / 72.53 / 27.73 / 15.51 / 9.95 & 19.41 & 82.30 & 45.22 & 16.49 & 8.67 \\
& Qwen3.8-Omni-Flash & 17.47 / 20.06 / 28.01 / 0.23 / 0.06 & 20.26 / 20.78 / 11.59 / 68.83 / 65.96 & 14.39 / 17.71 / 7.79 / 55.64 / 52.43 & 17.37 & 19.52 & 15.80 & 41.57 & 39.48 \\
& GPT-6.3 Astra & 14.31 / 15.05 / 19.86 / 31.48 / 16.91 & 19.87 / 20.18 / 14.80 / 36.59 / 19.37 & 16.83 / 17.15 / 11.86 / 34.95 / 17.63 & 17.00 & 17.46 & 15.51 & 34.34 & 17.97 \\
& MOSS-Transcribe-Diarize & 15.63 / 16.25 / 16.80 / 31.85 / 21.88 & 15.20 / 15.44 / 5.80 / 81.82 / 81.88 & 15.49 / 15.77 / 5.53 / 66.78 / 78.42 & 15.44 & 15.82 & 9.38 & 60.15 & 60.73 \\
& dots.scribe (Full SFT) & 15.93 / 16.66 / 17.99 / 42.87 / 26.48 & 23.80 / 23.97 / 14.19 / 67.61 / 64.47 & 16.97 / 17.35 / 7.89 / 64.54 / 70.29 & 18.90 & 19.33 & 13.36 & 58.34 & 53.75 \\
& \textbf{dots.scribe-mini (Ours)} & \textbf{12.35} / \textbf{12.90} / 9.11 / \textbf{79.97} / 78.36 & 15.71 / 15.90 / 4.62 / \textbf{84.93} / 87.08 & 15.09 / 15.61 / 4.94 / 65.48 / 70.82 & 14.38 & 14.80 & 6.22 & \textbf{76.79} & 78.75 \\
& \textbf{dots.scribe (Ours)} & 12.36 / 12.98 / \textbf{9.07} / 74.34 / \textbf{82.00} & \textbf{15.09} / \textbf{15.31} / \textbf{4.58} / 84.67 / \textbf{89.09} & \textbf{13.60} / \textbf{14.08} / \textbf{4.44} / \textbf{68.76} / \textbf{83.13} & \textbf{13.68} & \textbf{14.12} & \textbf{6.03} & 75.92 & \textbf{84.74} \\
\midrule
\multicolumn{2}{l}{\textbf{6-Split Macro: dots.scribe-mini (Ours)}} & 12.81 / 13.25 / 8.86 / 80.50 / 81.00 & 16.78 / 16.99 / 5.01 / 85.13 / 87.14 & 15.06 / 15.40 / 4.91 / 65.68 / 76.14 & 14.88 & 15.21 & \textbf{6.26} & \textbf{77.10} & 81.43 \\
\multicolumn{2}{l}{\textbf{6-Split Macro: dots.scribe (Ours)}} & 12.93 / 13.34 / 9.31 / 74.15 / 81.09 & 16.26 / 16.49 / 5.04 / 85.19 / 89.06 & 13.73 / 14.05 / 4.49 / 68.67 / 83.55 & \textbf{14.30} & \textbf{14.62} & 6.28 & 76.00 & \textbf{84.57} \\
\bottomrule
\end{tabular}%
}
\end{table}

\begin{figure}[t]
\centering
\includegraphics[width=\textwidth]{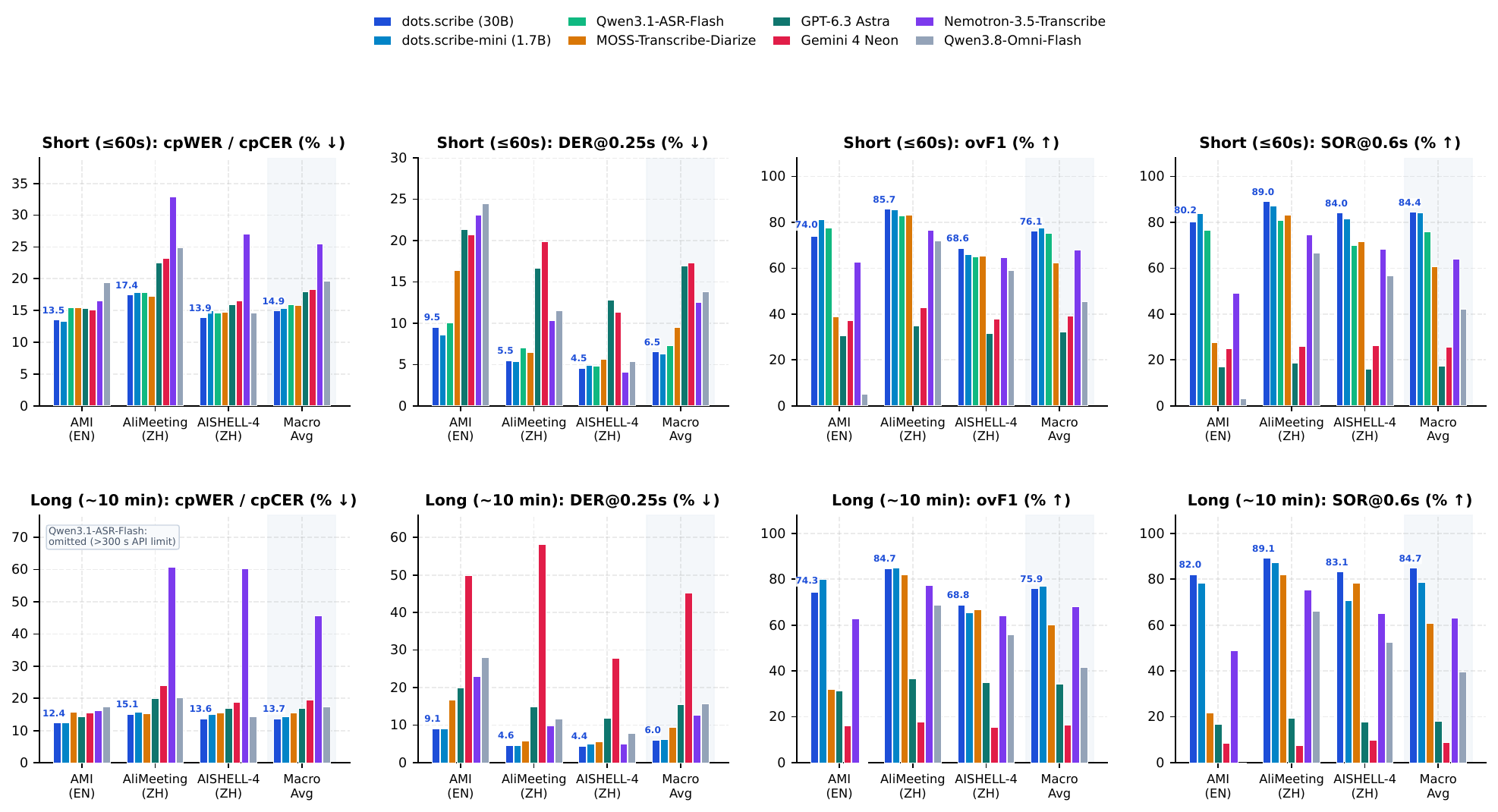}
\caption{Per-dataset and macro-average comparison across Short ($\le 60\text{ s}$, top row) and Long ($\sim 10\text{ min}$, bottom row) splits on AMI (EN), AliMeeting (ZH), and AISHELL-4 (ZH) for \texttt{cpWER/cpCER} ($\downarrow$), \texttt{DER@0.25s} ($\downarrow$), \texttt{ovF1} ($\uparrow$), and \texttt{SOR@0.6s} ($\uparrow$). Both \textbf{dots.scribe (30B)} and \textbf{dots.scribe-mini (1.7B)} lead across transcription, diarization, and overlap metrics, and improve further when scaling from 1-minute clips to 10-minute meetings.}
\label{fig:short_long}
\end{figure}

Table~\ref{tab:core_3suite} and Figure~\ref{fig:short_long} highlight the performance of \textbf{dots.scribe (30B)} and \textbf{dots.scribe-mini (1.7B)} along three core dimensions:

\begin{enumerate}[leftmargin=1.5em]
    \item \textbf{Bilingual Speaker Attribution and Diarization Accuracy}: Both sizes maintain strong diarization and speaker-attributed transcription across English and Chinese meetings without sharp language asymmetry. Averaged over all six Short and Long splits (2,359 recordings), \textbf{dots.scribe (30B)} achieves \textbf{6.28\%} macro \texttt{DER@0.25s}, \textbf{14.30\%} macro \texttt{cpWER/cpCER}, and \textbf{14.62\%} macro \texttt{tcpWER/tcpCER@5s}, while the compact 1.7B \textbf{dots.scribe-mini} achieves \textbf{6.26\%} macro \texttt{DER@0.25s}, \textbf{14.88\%} \texttt{cpWER/cpCER}, and \textbf{15.21\%} \texttt{tcpWER/tcpCER@5s}---outperforming every open-weight and commercial baseline across all five 6-split metrics. Together, the two models sweep first place across every metric on all three corpora of the 196 Long sessions. Relative to our pre-RL baseline \texttt{dots.scribe (Full SFT)}, GSPO-token post-training nearly halves overall \texttt{DER@0.25s} ($12.10\% \to \mathbf{6.28\%}$) while lowering \texttt{cpWER/cpCER} by \textbf{4.00 pp} ($18.30\% \to \mathbf{14.30\%}$).
    \item \textbf{High Overlap Awareness Without Conservative Reward Collapse}: A subtle pitfall in multi-speaker ASR optimization is conservative \emph{overlap avoidance}, which arises directly from metric asymmetry. Let $p_{\text{ov}}$ denote the active overlap fraction in a conversation (typically $8\%$--$25\%$). When an uncertain concurrent turn is emitted with an imprecise boundary or swapped speaker label, it incurs both False Alarm or Speaker Confusion penalties in \texttt{DER} and a double edit-distance penalty (one insertion on the wrong speaker plus one deletion on the true speaker) in \texttt{cpWER}. By contrast, simply suppressing or serializing the secondary speaker incurs at most a single Miss or deletion penalty over the smaller $p_{\text{ov}}$ region. Models trained solely against unweighted lexical or diarization objectives can therefore drift toward a conservative optimum that keeps false alarms low while discarding simultaneous speech; for example, even under its official XML prompt with \texttt{xhigh} thinking, Qwen3.8-Omni-Flash recovers Chinese overlaps well (68.83\%--71.83\% \texttt{ovF1} on AliMeeting) yet almost completely serializes English overlaps (5.07\% \texttt{ovF1} on AMI Short and 0.23\% on AMI Long, driving English DER Miss to 19.84\%--23.43\%). By pairing overlap-preserving supervision with GSPO-token rewards that jointly enforce speaker coverage, boundary accuracy, and lexical fidelity, both \textbf{dots.scribe (30B)} and \textbf{dots.scribe-mini (1.7B)} escape this conservative equilibrium: 30B lifts 6-split macro \texttt{SOR@0.6s} by \textbf{29.29 pp} over Full SFT ($55.28\% \to \mathbf{84.57\%}$) and \texttt{ovF1} by \textbf{17.30 pp} ($58.70\% \to \mathbf{76.00\%}$), while \textbf{dots.scribe-mini} achieves the highest 6-split macro \texttt{ovF1} (\textbf{77.10\%}) alongside \textbf{81.43\%} \texttt{SOR@0.6s}.
    \item \textbf{Duration Consistency and Insensitivity to Segmentation}: Rather than degrading on longer inputs, both models stay stable across recording durations and benefit from longer continuous acoustic context without sliding windows. Moving from Short ($\le 60\text{ s}$) excerpts to continuous Long ($\sim 10\text{ min}$) meetings improves every core average on \textbf{dots.scribe (30B)}---macro \texttt{DER@0.25s} drops from 6.53\% to \textbf{6.03\%} ($-0.50\text{ pp}$), \texttt{cpWER/cpCER} from 14.93\% to \textbf{13.68\%} ($-1.25\text{ pp}$), and \texttt{tcpWER/tcpCER@5s} from 15.13\% to \textbf{14.12\%} ($-1.01\text{ pp}$) with steady \texttt{SOR@0.6s} ($84.39\% \to \mathbf{84.74\%}$)---and follows the same trend on \textbf{dots.scribe-mini} (\texttt{cp}: $15.38\% \to 14.38\%$; \texttt{tcp@5s}: $15.62\% \to 14.80\%$; \texttt{DER@0.25s}: $6.30\% \to 6.22\%$). Because interleaved decimal timestamps anchor global time, the gap between \texttt{tcp@5s} and untimed \texttt{cp} on 10-minute audio remains within \textbf{0.44 pp} (30B) and \textbf{0.42 pp} (Mini), whereas Qwen3.8-Omni-Flash's \texttt{tcp@5s}--\texttt{cp} gap widens 3.6$\times$ from $+0.60\text{ pp}$ on Short to $+2.15\text{ pp}$ on Long (with 2/196 Long clips truncating in repetition loops) and Gemini 4 Neon suffers severe long-form drift ($82.30\%$ Long \texttt{tcp@5s}). In addition, GSPO-token eliminates all 17 repetition-induced truncations observed in Full SFT across the 2,359 recordings.
\end{enumerate}

\FloatBarrier
\subsection{Official Blind Far-Field Evaluation and Long-Form Frontier}
\label{sec:res_notsofar}

\begin{table}[!ht]
\centering
\caption{Unified full-metric evaluation on the official blind single-channel test set of the CHiME-8 NOTSOFAR-1 Distant Meeting Transcription Challenge (\texttt{eval\_set}, 160 full-length sessions, 3--7 speakers, 9,482 \texttt{SOR@0.6s} events) using the official CHiME-8 Whisper normalizer. Qwen3.1-ASR-Flash is omitted because all 160 sessions (355--489 s) exceed its 300 s native API limit; Nemotron-3.5-Transcribe emits untimed text on NOTSOFAR-1, so its \texttt{tcpWER@5s} is not reported. $^\dagger$Qwen3.8-Omni-Flash (official XML prompt + \texttt{xhigh}, lossless FLAC) completes all 160 sessions without truncation, but outputs 28 fragmented speaker IDs on 1/160 session (\texttt{MTG\_32191\_sc\_panacast\_0}), exceeding MeetEval's 20-speaker permutation limit; its \texttt{tcpWER@5s} and \texttt{cpWER} are therefore scored on 159/160 sessions, while diarization, overlap, and exact speaker count cover all 160/160 sessions. Additional published single-metric \texttt{tcpWER@5s} baselines are compared in Figure~\ref{fig:notsofar_frontier}a.}
\label{tab:notsofar_eval}
\small
\setlength{\tabcolsep}{4.2pt}
\resizebox{\textwidth}{!}{%
\begin{tabular}{llcccccc}
\toprule
\textbf{System / Model} & \textbf{Paradigm (Lang.)} & \textbf{tcpWER@5s} $\downarrow$ & \textbf{cpWER} $\downarrow$ & \textbf{DER@0.25s} $\downarrow$ & \textbf{ovF1} $\uparrow$ & \textbf{SOR@0.6s} $\uparrow$ & \textbf{Exact Spk} $\uparrow$ \\
\midrule
Gemini 4 Neon & Commercial Multimodal (Multi) & 74.27 & 25.79 & 53.22 & 28.92 & 19.62 & 87.50\% \\
Qwen3.8-Omni-Flash$^\dagger$ & Commercial Omni API (Multi) & 41.41 & 39.22 & 22.66 & 12.79 & 7.16 & 58.13\% \\
MOSS-Transcribe-Diarize & Open Unified E2E 0.9B (EN/ZH) & 29.18 & 28.20 & 11.09 & 66.57 & 57.48 & 60.00\% \\
Nemotron-3.5-Transcribe & Open Modular 30B-A4B (Multi) & \text{--} & 25.68 & 6.67 & 81.48 & 85.41 & 77.50\% \\
GPT-6.3 Astra & Commercial Multimodal (Multi) & \textbf{22.76} & \textbf{22.12} & 12.25 & 46.33 & 29.57 & \textbf{96.25\%} \\
\textbf{dots.scribe-mini (Ours)} & \textbf{Open Unified E2E 2.35B (EN/ZH)} & 25.56 & 24.67 & 6.26 & \textbf{87.20} & \textbf{93.02} & 68.75\% \\
\textbf{dots.scribe (Ours)} & \textbf{Open Unified E2E 30B-A3B (EN/ZH)} & 23.25 & 22.50 & \textbf{5.43} & 85.19 & 91.90 & 83.12\% \\
\bottomrule
\end{tabular}%
}
\end{table}

\begin{figure}[!ht]
\centering
\includegraphics[width=\textwidth]{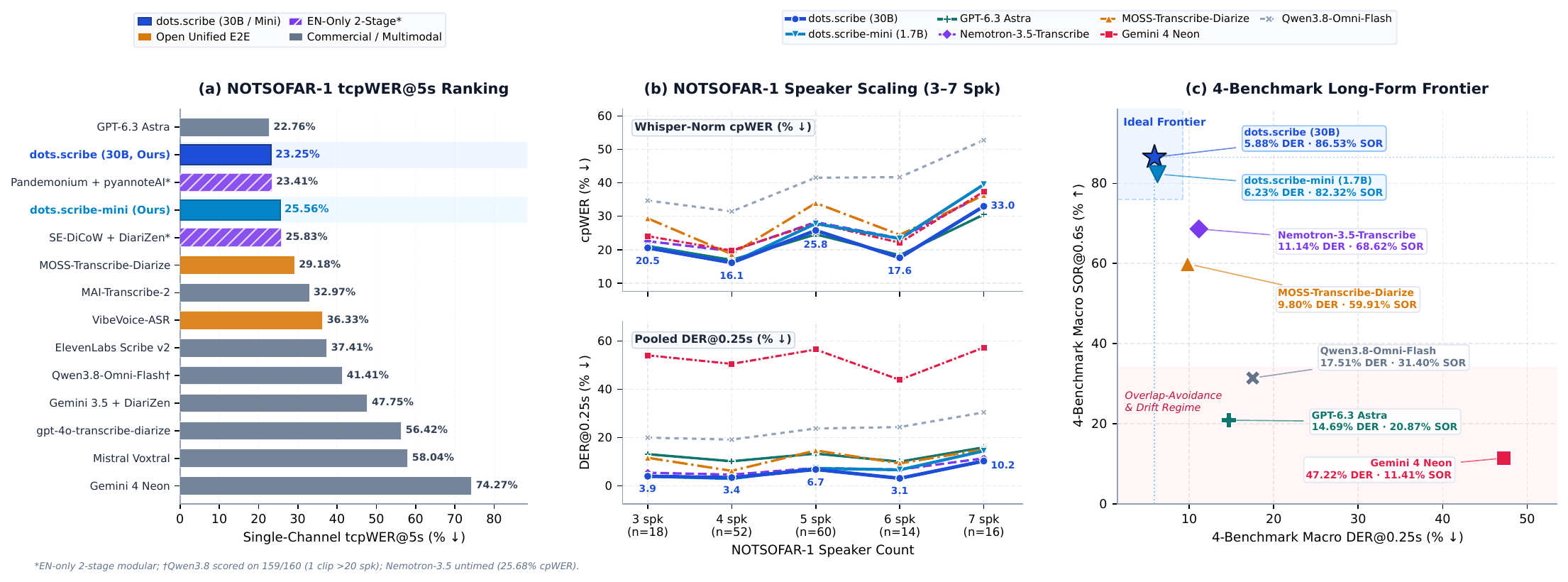}
\caption{CHiME-8 NOTSOFAR-1 evaluation and 4-benchmark long-form synthesis. \textbf{(a)} Single-channel \texttt{tcpWER@5s} ($\downarrow$) ranking comparing our unified evaluations (including \textbf{dots.scribe 30B} and \textbf{dots.scribe-mini}) with published open, commercial, and English-only two-stage modular results~\citep{polok2026sedicow,han2025diarizen,polok2026pandemonium,vibevoice2026asr}. \textbf{(b)} Stacked scaling across 3 to 7 reference speakers on NOTSOFAR-1 for \texttt{cpWER} (top) and \texttt{DER@0.25s} (bottom). \textbf{(c)} Four-benchmark long-form frontier plotting macro \texttt{DER@0.25s} ($\downarrow$) against \texttt{SOR@0.6s} ($\uparrow$) across AMI Long, AliMeeting Long, AISHELL-4 Long, and NOTSOFAR-1.}
\label{fig:notsofar_frontier}
\end{figure}

Table~\ref{tab:notsofar_eval} and Figure~\ref{fig:notsofar_frontier} report official blind evaluation on the 160 CHiME-8 NOTSOFAR-1 single-channel sessions across unseen meeting rooms and unseen speakers. \textbf{dots.scribe (30B)} achieves \textbf{23.25\%} \texttt{tcpWER@5s}, \textbf{22.50\%} \texttt{cpWER}, \textbf{5.43\%} \texttt{DER@0.25s}, \textbf{85.19\%} \texttt{ovF1}, \textbf{91.90\%} \texttt{SOR@0.6s}, and \textbf{83.12\%} exact speaker-count accuracy, while the compact \textbf{dots.scribe-mini (1.7B)} reaches \textbf{25.56\%} \texttt{tcpWER@5s}, \textbf{24.67\%} \texttt{cpWER}, \textbf{6.26\%} \texttt{DER@0.25s}, and the highest overall \texttt{ovF1} (\textbf{87.20\%}) and \texttt{SOR@0.6s} (\textbf{93.02\%}):
\begin{itemize}[leftmargin=1.5em]
    \item \textbf{Standing Across Open, Commercial, and Two-Stage Systems (Figure~\ref{fig:notsofar_frontier}a)}: Among open-weight models, \textbf{dots.scribe (30B)} lowers \texttt{tcpWER@5s} by \textbf{5.93 pp} over MOSS-Transcribe-Diarize (23.25\% vs.\ 29.18\%) and by \textbf{13.08 pp} over VibeVoice-ASR (36.33\%), while \textbf{dots.scribe-mini} (25.56\%) also outperforms MOSS-Transcribe-Diarize by \textbf{3.62 pp} and edges past the English-only two-stage pipeline SE-DiCoW + DiariZen~\citep{polok2026sedicow,han2025diarizen} (25.83\%). Both models compare favorably with published commercial APIs including MAI-Transcribe-2 (32.97\%), ElevenLabs Scribe v2 (37.41\%), and \texttt{gpt-4o-transcribe-diarize} (56.42\%)~\citep{polok2026pandemonium}, as well as Qwen3.8-Omni-Flash (41.41\%, which suffers 26.0\% word deletions and 12.79\% \texttt{ovF1}). Without external clustering, \textbf{dots.scribe (30B)} matches Pandemonium + pyannoteAI Precision-3 (23.41\%). GPT-6.3 Astra attains slightly lower lexical error (\textbf{22.76\%} \texttt{tcpWER@5s}) and higher speaker-count accuracy (\textbf{96.25\%}), yet serializes simultaneous turns (Appendix~\ref{app:qualitative}), incurring \textbf{12.25\%} \texttt{DER@0.25s} and recalling only \textbf{29.57\%} of sustained overlaps versus \textbf{91.90\%} (30B) and \textbf{93.02\%} (Mini).
    \item \textbf{Scaling Across 3 to 7 Speakers (Figure~\ref{fig:notsofar_frontier}b)}: Disaggregated by participant count on NOTSOFAR-1, \textbf{dots.scribe (30B)} stays strong across all five strata, maintaining \textbf{10.22\%} \texttt{DER@0.25s} and \textbf{86.15\%} \texttt{SOR@0.6s} even in 7-speaker far-field sessions ($n=16$; vs.\ 11.37\% DER for Nemotron-3.5-Transcribe and 15.89\% DER / 20.80\% \texttt{SOR@0.6s} for GPT-6.3 Astra). Notably, \textbf{dots.scribe-mini} matches or edges the 30B flagship on 3--4 speakers (3.92\% / \textbf{2.95\%} DER and 20.88\% / 16.11\% \texttt{cpWER}), whereas the 30B model retains a clear capacity advantage on denser 6--7 speaker rooms (3.06\% / 10.22\% vs.\ 6.58\% / 14.40\% DER, and 83.12\% vs.\ 68.75\% overall exact speaker-count accuracy).
    \item \textbf{Four-Benchmark Long-Form Overlap Frontier (Figure~\ref{fig:notsofar_frontier}c)}: Summarizing all four native long-form benchmarks (AMI Long, AliMeeting Long, AISHELL-4 Long, and NOTSOFAR-1), both \textbf{dots.scribe (30B)} (\textbf{5.88\%} macro \texttt{DER@0.25s}, \textbf{86.53\%} \texttt{SOR@0.6s}) and \textbf{dots.scribe-mini (1.7B)} (\textbf{6.23\%} \texttt{DER@0.25s}, \textbf{82.32\%} \texttt{SOR@0.6s}, and a leading \textbf{79.39\%} \texttt{ovF1}) occupy the top-left frontier. In contrast, Nemotron-3.5-Transcribe remains bounded by upstream diarizer misses (11.14\% DER, 68.62\% \texttt{SOR@0.6s}), MOSS-Transcribe-Diarize drops most English overlaps (9.80\% DER, 59.91\% \texttt{SOR@0.6s}), Qwen3.8-Omni-Flash exhibits severe English overlap avoidance (17.51\% DER, 31.40\% \texttt{SOR@0.6s}), GPT-6.3 Astra serializes simultaneous speech (14.69\% DER, 20.87\% \texttt{SOR@0.6s}), and unanchored timestamps in Gemini 4 Neon drift across multi-minute sessions (47.22\% DER, 11.41\% \texttt{SOR@0.6s}).
\end{itemize}

\FloatBarrier
\subsection{Out-of-Domain Evaluation}
\label{sec:internal_ood}

\begin{table}[!ht]
\centering
\caption{Overall evaluation on the 133-clip bilingual out-of-domain (OOD) test set (Section~\ref{sec:benchmarks}). Diarization reports \texttt{DER@0.25s} (\texttt{Miss} / \texttt{FA} / \texttt{Conf}), \texttt{ovF1}, all-event \texttt{SOR@0s} (Section~\ref{sec:metrics}), and language-split \texttt{DER@0.25s} under the 600 ms pause convention (unmerged raw \texttt{DER@0.25s}: \textbf{16.39\%} vs.\ 17.63\% Nemotron-3.5 and 18.95\% MOSS). Transcription covers the 93 boundary-complete clips, scored with CER for Chinese and WER for English. Values in \%.}
\label{tab:internal_ood}
\small
\setlength{\tabcolsep}{4.0pt}
\resizebox{\textwidth}{!}{%
\begin{tabular}{lccccccc}
\toprule
\multirow{2}{*}{\textbf{Model}} & \multicolumn{3}{c}{\textbf{Overall Diarization \& Overlap (133 Clips)}} & \multicolumn{2}{c}{\textbf{Lang.\ DER@0.25s}} & \multicolumn{2}{c}{\textbf{Transcription (93 Clips)}} \\
\cmidrule(lr){2-4}\cmidrule(lr){5-6}\cmidrule(lr){7-8}
& \textbf{DER@0.25s (Miss / FA / Conf)} $\downarrow$ & \textbf{ovF1} $\uparrow$ & \textbf{SOR@0s} $\uparrow$ & \textbf{ZH (73)} $\downarrow$ & \textbf{EN (60)} $\downarrow$ & \textbf{ZH (35): CER / cpCER} $\downarrow$ & \textbf{EN (58): WER / cpWER} $\downarrow$ \\
\midrule
MOSS-Transcribe-Diarize & 19.31 (11.52 / \textbf{2.29} / \textbf{5.50}) & 25.65 & 12.07 & 21.35 & 14.94 & 19.31 / \textbf{32.15} & \textbf{17.78} / 20.78 \\
Nemotron-3.5-Transcribe & 18.23 (9.80 / 2.42 / 6.01) & 64.26 & 46.69 & 23.07 & 7.85 & 39.03 / 59.41 & 37.23 / 38.17 \\
\textbf{dots.scribe (Ours)} & \textbf{16.28} (\textbf{4.40} / 3.86 / 8.01) & \textbf{69.54} & \textbf{68.90} & \textbf{20.27} & \textbf{7.71} & \textbf{16.01} / 33.86 & 17.87 / \textbf{15.42} \\
\bottomrule
\end{tabular}%
}
\end{table}

Table~\ref{tab:internal_ood} reports overall diarization, overlap, and transcription results on the 133-clip bilingual OOD test set (Section~\ref{sec:benchmarks}). On diarization and overlap, \textbf{dots.scribe} ranks first on every column, achieving the lowest overall \texttt{DER@0.25s} (\textbf{16.28\%} under the 600 ms pause convention; \textbf{16.39\%} raw), the highest \texttt{ovF1} (\textbf{69.54\%}), and the highest all-event \texttt{SOR@0s} (\textbf{68.90\%}, outperforming Nemotron-3.5-Transcribe by \textbf{22.21 pp} and MOSS-Transcribe-Diarize by \textbf{56.83 pp}). By language, \textbf{dots.scribe} leads both Chinese (\textbf{20.27\%} vs.\ 21.35\% for MOSS-Transcribe-Diarize) and English (\textbf{7.71\%} vs.\ 7.85\% for Nemotron-3.5-Transcribe) \texttt{DER@0.25s}. Transcription results on the 93 boundary-complete clips differ by language. On the 58 English clips, \textbf{dots.scribe} achieves the lowest \texttt{cpWER} (\textbf{15.42\%} vs.\ 20.78\% for MOSS-Transcribe-Diarize), while its speaker-agnostic WER is on par with MOSS-Transcribe-Diarize (17.87\% vs.\ 17.78\%). On the 35 Chinese clips, \textbf{dots.scribe} achieves the lowest CER (\textbf{16.01\%} vs.\ 19.31\%), but MOSS-Transcribe-Diarize retains a narrow edge on \texttt{cpCER} (32.15\% vs.\ 33.86\%), consistent with the higher speaker confusion of \textbf{dots.scribe} discussed below.

Table~\ref{tab:internal_ood_domains} reports category-level \texttt{DER@0.25s} across all eight open-domain categories (aggregating per-scenario \texttt{DER@0.25s} weighted by clip count). \textbf{dots.scribe} leads seven of the eight categories (covering 114 of 133 clips, or 85.7\%), achieving clear margins in interviews, podcasts, and field reporting (\textbf{9.04\%} vs.\ 11.83\% for Nemotron-3.5-Transcribe), public affairs, debates, and hearings (\textbf{8.68\%} vs.\ 9.85\%), general open-domain excerpts (\textbf{7.84\%} vs.\ 7.96\%), social gaming and lifestyle vlogs (\textbf{20.63\%} vs.\ 21.78\%), sports and esports commentary (\textbf{10.04\%} vs.\ 13.99\%), stage comedy and live improv (\textbf{14.68\%} vs.\ 20.23\% for MOSS-Transcribe-Diarize), and academic, classroom, and work discussions (\textbf{1.11\%} vs.\ 4.56\% for MOSS-Transcribe-Diarize). The sole category where a baseline leads is fast-cut variety shows and ensemble dramas (19 clips), where MOSS-Transcribe-Diarize achieves lower diarization error (\textbf{36.92\%} vs.\ 43.53\%) due to its lower overall speaker-confusion rate (5.50\% vs.\ 8.01\%) on brief off-screen voices and abrupt scene cuts.

\begin{table}[!ht]
\centering
\caption{Category-level \texttt{DER@0.25s} ($\downarrow$, \%) grouping all 18 labeled open-domain scenarios (108 clips) plus the 25 untagged general open-domain excerpts (133/133 clips total) into eight categories under the unified 600 ms pause convention. Multi-scenario categories aggregate per-scenario \texttt{DER@0.25s} weighted by clip count. Best result in each category is shown in bold.}
\label{tab:internal_ood_domains}
\small
\setlength{\tabcolsep}{6.0pt}
\resizebox{0.98\textwidth}{!}{%
\begin{tabular}{lcccc}
\toprule
\textbf{Open-Domain Category} & \textbf{Clips} & \textbf{MOSS-Transcribe-Diarize} & \textbf{Nemotron-3.5-Transcribe} & \textbf{dots.scribe (Ours)} \\
\midrule
Interviews, Podcasts \& Field Reporting & 32 & 13.92 & 11.83 & \textbf{9.04} \\
Public Affairs, Debates \& Hearings & 30 & 15.49 & 9.85 & \textbf{8.68} \\
General Open-Domain (Unassigned Tag) & 25 & 12.61 & 7.96 & \textbf{7.84} \\
Variety Shows \& Ensemble Dramas & 19 & \textbf{36.92} & 46.21 & 43.53 \\
Social Gaming \& Lifestyle Vlogs & 12 & 25.71 & 21.78 & \textbf{20.63} \\
Sports \& Esports Commentary & 7 & 14.21 & 13.99 & \textbf{10.04} \\
Stage Comedy \& Live Improv & 5 & 20.23 & 21.01 & \textbf{14.68} \\
Academic, Classroom \& Work Discussions & 3 & 4.56 & 6.15 & \textbf{1.11} \\
\bottomrule
\end{tabular}%
}
\end{table}

\paragraph{Robustness to Longer Input Context.}
We also test whether hearing more surrounding audio helps or hurts. Each annotated excerpt is padded with audio before and after it from the same source recording, giving total inputs of 2, 4, 6, 8, and 10 minutes. The model transcribes the full input, but scoring is always restricted to the original excerpt and its original annotation. We keep an excerpt for this comparison only when its source recording is long enough to build all five lengths, which leaves 71 excerpts (31 Chinese, 40 English). From the original excerpt to the 10-minute input, \textbf{dots.scribe} lowers \texttt{DER@0.25s} from 9.66\% to \textbf{8.83\%}, whereas MOSS-Transcribe-Diarize and Nemotron-3.5-Transcribe degrade by $+0.51$ and $+0.94\text{ pp}$. On the 58 of these excerpts where no model truncates at any length, \textbf{dots.scribe} stays flat ($7.96\% \to 7.91\%$), while the two baselines still degrade ($+0.56$ and $+0.61\text{ pp}$). Across all original and extended inputs, \textbf{dots.scribe} produces valid JSON with zero length-limit truncations, compared with 9 truncations for MOSS-Transcribe-Diarize and 32 for Nemotron-3.5-Transcribe.

\FloatBarrier
\subsection{Single-Speaker Regression and JSON Format Stability}
\label{sec:single_spk}

Having established multi-speaker transcription, diarization, and overlap accuracy across both public meetings and open-domain conversations, a practical remaining question for any unified SA-ASR model is whether multi-party optimization degrades conventional single-speaker recognition or hallucinates extra speakers on single-speaker audio. Table~\ref{tab:single_spk} evaluates single-speaker English (LibriSpeech~\citep{panayotov2015librispeech} \texttt{test-clean} and \texttt{test-other}) and Chinese (AISHELL-1~\citep{bu2017aishell1} and AISHELL-2~\citep{du2018aishell2}) benchmarks under two prompt modes. The first mode uses a \textbf{Pure ASR Prompt} requesting plain-text transcription. The second mode uses our multi-speaker \textbf{Diarizer JSON Prompt} (Appendix~\ref{app:prompt_schema}), scoring concatenated segment text with the official Kimi-Audio-Evalkit normalizer~\citep{kimi2025audio} while tracking JSON validity, single-speaker hit rate ($\hat{N}_{\text{spk}} = 1$), and false speaker-split rate ($\hat{N}_{\text{spk}} \ge 2$).

\begin{table}[!ht]
\centering
\caption{Full-set single-speaker ASR regression on the locked release checkpoint across all 17,735 official English (WER $\downarrow$, \%) and Chinese (CER $\downarrow$, \%) test utterances, comparing the plain-text Pure ASR Prompt against the production Diarizer JSON Prompt.}
\label{tab:single_spk}
\small
\setlength{\tabcolsep}{4.0pt}
\resizebox{\textwidth}{!}{%
\begin{tabular}{lrcccccc}
\toprule
\textbf{Benchmark} & \textbf{Utterances} & \textbf{Metric} & \textbf{Pure ASR Prompt} & \textbf{Diarizer JSON Prompt} & \textbf{JSON Valid} $\uparrow$ & \textbf{$\hat{N}_{\text{spk}}=1$ Hit} $\uparrow$ & \textbf{False-Split ($\ge 2$)} $\downarrow$ \\
\midrule
LibriSpeech \texttt{test-clean} & 2,620 & WER $\downarrow$ & 1.54 & 1.56 & 100.0\% & 99.39\% & 0.61\% \\
LibriSpeech \texttt{test-other} & 2,939 & WER $\downarrow$ & 3.44 & 3.11 & 100.0\% & 98.60\% & 1.40\% \\
AISHELL-1 \texttt{test} & 7,176 & CER $\downarrow$ & 1.56 & 1.68 & 100.0\% & 99.96\% & 0.04\% \\
AISHELL-2 \texttt{test} & 5,000 & CER $\downarrow$ & 2.61 & 2.73 & 100.0\% & 99.96\% & 0.04\% \\
\midrule
\textbf{All Four Test Sets} & \textbf{17,735} & \text{--} & \text{--} & \text{--} & \textbf{100.0\%} & \textbf{99.65\%} & \textbf{0.35\%} \\
\bottomrule
\end{tabular}%
}
\end{table}

Table~\ref{tab:single_spk} shows that invoking \textbf{dots.scribe} through the production Diarizer JSON prompt preserves strong single-speaker accuracy across all 17,735 official test utterances ($1.56\%$ / $3.11\%$ WER on LibriSpeech; $1.68\%$ / $2.73\%$ CER on AISHELL-1/2). It stays within $0.02$--$0.12\text{ pp}$ of the Pure ASR Prompt on \texttt{test-clean}, AISHELL-1, and AISHELL-2, while improving \texttt{test-other} by $0.33\text{ pp}$ ($3.44\% \to 3.11\%$). Across all 17,735 utterances, the Diarizer JSON prompt maintains \textbf{100.0\%} JSON validity with zero length-limit truncations, achieving a \textbf{99.65\%} overall single-speaker hit rate and only \textbf{0.35\%} false speaker splits ($0.04\%$ on both Chinese benchmarks and $0.61\%$--$1.40\%$ on English audiobooks, mainly on passages containing quoted dialogue spoken in distinct character voices).

\FloatBarrier
\subsection{Ablation on Interleaved Temporal Alignment}
\label{sec:ablation_temporal}

To validate our interleaved decimal timestamp design (Section~\ref{sec:temporal}), we conducted a controlled pilot SFT comparison on Qwen3-Omni-30B-A3B-Instruct across three input layouts under matched data and training settings: \textbf{no temporal markers} (contiguous acoustic features under standard RoPE~\citep{su2024roformer}), an input-only special \texttt{<AUD\_TICK>} token every 2 seconds ($+1$ vocabulary entry with LM-head slicing), and our \textbf{interleaved decimal timestamps}. As shown in Table~\ref{tab:sft_temporal}, randomly initialized \texttt{<AUD\_TICK>} embeddings slightly degrade short-clip cpWER ($21.85\% \to 23.19\%$), whereas native decimal markers preserve short-clip accuracy (\textbf{21.11\%} cpWER, \textbf{19.12\%} DER@0.25s) while substantially reducing timestamp drift on 10-minute AMI Long sessions (\textbf{26.47\%} cpWER and \textbf{21.76\%} DER@0.25s, lowering error by \textbf{8.64 pp} cpWER and \textbf{7.96 pp} DER@0.25s over unmarked audio, and by \textbf{3.20 pp} and \textbf{1.94 pp} over \texttt{<AUD\_TICK>}).

\begin{table}[!ht]
\centering
\caption{Controlled pilot SFT comparison of the three temporal alignment layouts on Qwen3-Omni-30B-A3B-Instruct (matched data subset and training schedule, prior to full-scale SFT and RL) on AMI Short ($\le 60\text{ s}$, 602 clips) and AMI Long ($\sim 10\text{ min}$, 56 sessions) under the unified 600 ms pause convention. Metrics are reported in \%.}
\label{tab:sft_temporal}
\small
\setlength{\tabcolsep}{5.5pt}
\resizebox{\textwidth}{!}{%
\begin{tabular}{lccccc}
\toprule
\multirow{2}{*}{\textbf{Temporal Alignment}} & \multirow{2}{*}{\textbf{Vocab Exp.}} & \multicolumn{2}{c}{\textbf{AMI Short ($\le 60\text{ s}$)}} & \multicolumn{2}{c}{\textbf{AMI Long ($\sim 10\text{ min}$)}} \\
\cmidrule(lr){3-4}\cmidrule(lr){5-6}
& & cpWER $\downarrow$ & DER@0.25s $\downarrow$ & cpWER $\downarrow$ & DER@0.25s $\downarrow$ \\
\midrule
No temporal markers & None & 21.85 & 19.64 & 35.11 & 29.72 \\
Special \texttt{<AUD\_TICK>} token (2 s) & $+1$ & 23.19 & 19.37 & 29.67 & 23.70 \\
\textbf{Interleaved decimal timestamps (2 s, Ours)} & \textbf{None} & \textbf{21.11} & \textbf{19.12} & \textbf{26.47} & \textbf{21.76} \\
\bottomrule
\end{tabular}%
}
\end{table}

\FloatBarrier
% ==============================================================================
\section{Limitations and Conclusion}
\label{sec:conclusion}
% ==============================================================================

\paragraph{Limitations and Future Work.}
Despite strong overall performance, several qualitative limitations remain in the current release. First, in expressive open-domain media or crowded discussions with similar voices, actively transcribing rapid overlapping speech increases speaker confusion relative to structured meetings. Second, speaker-count accuracy in reverberant far-field rooms still trails leading commercial multimodal systems (particularly for the compact 1.7B model on 6--7 speaker rooms), while utterance-level token timestamps remain slightly coarser on tight turn boundaries than dedicated frame-level diarizers (reflected in slightly higher boundary false alarms). Third, the models primarily target 2--8 speaker conversations within finite single-pass contexts (64K / $\sim$25--30 min for 30B; 80K / 20 min recommended and up to 40 min for Mini), with reduced accuracy in larger groups. In addition, the models currently operate offline over full recordings and focus on English and Mandarin Chinese. Looking ahead, we aim to improve speaker identity consistency, participant-count estimation, and boundary precision across unconstrained conversational domains. We will also extend \textbf{dots.scribe} toward native hour-scale modeling, low-latency streaming inference, and broader multilingual and dialectal support.

\paragraph{Conclusion.}
We introduced \textbf{dots.scribe}, a unified end-to-end bilingual speaker-attributed ASR model combining a 0.65B audio tower with a 30B-parameter (3B active) MoE language model, together with its lightweight companion \textbf{dots.scribe-mini} (1.7B dense LM; $\sim$2.35B total parameters, distilled from the 30B model and refined with the same GSPO-token RL algorithm). Combining interleaved decimal timestamps with dual-track synthetic multi-party data, 64K-context supervised fine-tuning, and GSPO-token post-training enables accurate temporal grounding without vocabulary expansion, consistent speaker tracking across short clips and 10-minute multi-speaker recordings, and direct resolution of heavy overlapping speech without external diarizers or sliding windows. Across the 600 ms pause-normalized bilingual Short/Long meeting splits (released on Open-Bench) and the official blind CHiME-8 NOTSOFAR-1 single-channel evaluation, both \textbf{dots.scribe} and \textbf{dots.scribe-mini} achieve state-of-the-art diarization and suite-level overlap recall alongside competitive speaker-attributed transcription accuracy, with the 30B flagship further leading on the 18-scenario out-of-domain test set.

\clearpage
\section*{Contributors}

\textbf{dots.scribe} is jointly developed by \textbf{dots, Xiaohongshu Inc.}$^{1}$ and the \textbf{X-LANCE Lab}$^{2}$ at the School of Computer Science, Shanghai Jiao Tong University, in collaboration with \textbf{Nanjing University}$^{3}$. The contributing teams collaborated on data curation, model design, the training recipe, and evaluation, and the checkpoints, code, and this report are released jointly.

\medskip
\noindent\textbf{Authors:} Yufeng Ma$^{1*}$, Jing Peng$^{2*\dagger}$, Junfeng Tian$^{1}$, Da Zheng$^{1}$, Bohan Li$^{2\dagger}$, Hankun Wang$^{2\dagger}$, Shi Lian$^{1}$, Changtao Li$^{1}$, Chiyang Zeng$^{1}$, Yun Xing$^{1}$, Yun Tian$^{1}$, La Mi$^{1}$, Hongye Luan$^{1}$, Colin Zhang$^{1}$, Shuai Wang$^{3}$, Kai Yu$^{2}$.

\smallskip
\noindent{\small $^{1}$dots, Xiaohongshu Inc. \quad $^{2}$X-LANCE Lab, School of Computer Science, Shanghai Jiao Tong University. \quad $^{3}$Nanjing University. \quad $^{*}$Equal contribution. \quad $^{\dagger}$Work done during an internship at Xiaohongshu Inc.}

\bibliographystyle{plainnat}
\bibliography{references}

\begin{thebibliography}{59}
\providecommand{\natexlab}[1]{#1}
\providecommand{\url}[1]{\texttt{#1}}
\expandafter\ifx\csname urlstyle\endcsname\relax
  \providecommand{\doi}[1]{doi: #1}\else
  \providecommand{\doi}{doi: \begingroup \urlstyle{rm}\Url}\fi

\bibitem[Aronowitz et~al.(2026)Aronowitz, Kons, Dekel, Saon, and
  Hoory]{aronowitz2026saasr}
Hagai Aronowitz, Zvi Kons, Avihu Dekel, George Saon, and Ron Hoory.
\newblock Speaker attributed automatic speech recognition using speech aware
  {LLMs}.
\newblock \emph{arXiv preprint arXiv:2604.11269}, 2026.

\bibitem[Bain et~al.(2023)Bain, Huh, Han, and Zisserman]{bain2023whisperx}
Max Bain, Jaesung Huh, Tengda Han, and Andrew Zisserman.
\newblock {WhisperX}: Time-accurate speech transcription of long-form audio.
\newblock In \emph{Proc. Interspeech}, pages 4489--4493, 2023.

\bibitem[Bredin(2023)]{bredin2023pyannote}
Herv{\'e} Bredin.
\newblock {pyannote.audio} 2.1 speaker diarization pipeline: Principle,
  benchmark, and recipe.
\newblock In \emph{Proc. Interspeech}, pages 1983--1987, 2023.

\bibitem[Bu et~al.(2017)Bu, Du, Na, Wu, and Zheng]{bu2017aishell1}
Hui Bu, Jiayu Du, Xingyu Na, Bengu Wu, and Hao Zheng.
\newblock {AISHELL-1}: An open-source {Mandarin} speech corpus and a speech
  recognition baseline.
\newblock In \emph{Proc. O-COCOSDA}, pages 1--5, 2017.

\bibitem[Cai et~al.(2026)Cai, Wang, Meng, Wu, Wu, and
  Meng]{cai2026beyondmimicry}
Yunrui Cai, Dingdong Wang, Lingwei Meng, Xixin Wu, Zhiyong Wu, and Helen Meng.
\newblock Beyond mimicry: Constrained exploration with {GRPO} for joint
  multi-talker {ASR} and diarization under unknown speaker counts.
\newblock In \emph{Proc. Interspeech}, pages 4587--4591, 2026.

\bibitem[Campione and V{\'e}ronis(2002)]{campione2002silent}
Estelle Campione and Jean V{\'e}ronis.
\newblock A large-scale multilingual study of silent pause duration.
\newblock In \emph{Proc. Speech Prosody}, pages 199--202, 2002.

\bibitem[Carletta et~al.(2006)Carletta, Ashby, Bourban, Flynn, Guillemot, Hain,
  Kadlec, Karaiskos, Kraaij, Kronenthal, Lathoud, Lincoln, Lisowska, McCowan,
  Post, Reidsma, and Wellner]{carletta2006ami}
Jean Carletta, Simone Ashby, Sebastien Bourban, Mike Flynn, Ma{\"e}l Guillemot,
  Thomas Hain, Jaroslav Kadlec, Vasilis Karaiskos, Wessel Kraaij, Melissa
  Kronenthal, Guillaume Lathoud, Mike Lincoln, Agn{\`e}s Lisowska, Iain
  McCowan, Wilfried Post, Dennis Reidsma, and Pierre Wellner.
\newblock The {AMI} meeting corpus: A pre-announcement.
\newblock In \emph{Proc. MLMI}, volume 3869 of \emph{LNCS}, pages 28--39.
  Springer, 2006.

\bibitem[{dots.tts Team}(2026)]{dots2026tts}
{dots.tts Team}.
\newblock {dots.tts} technical report.
\newblock \emph{arXiv preprint arXiv:2606.07080}, 2026.

\bibitem[Du et~al.(2018)Du, Na, Liu, and Bu]{du2018aishell2}
Jiayu Du, Xingyu Na, Xuechen Liu, and Hui Bu.
\newblock {AISHELL-2}: Transforming {Mandarin} {ASR} research into industrial
  scale.
\newblock \emph{arXiv preprint arXiv:1808.10583}, 2018.

\bibitem[Fernandes and Choudhary(2026)]{fernandes2026anuvani}
Stephen Fernandes and Narayan Choudhary.
\newblock {Anuvani-Diarization}: Zero shot speaker diarization and annotation
  conventions across 22 languages.
\newblock \emph{arXiv preprint arXiv:2610.20327}, 2026.

\bibitem[Fiscus et~al.(2008)Fiscus, Ajot, and Garofolo]{fiscus2008rt07}
Jonathan~G. Fiscus, Jerome Ajot, and John~S. Garofolo.
\newblock The rich transcription 2007 meeting recognition evaluation.
\newblock In Rainer Stiefelhagen, Rachel Bowers, and Jonathan Fiscus, editors,
  \emph{Multimodal Technologies for Perception of Humans: International
  Evaluation Workshops CLEAR 2007 and RT 2007}, volume 4625 of \emph{LNCS},
  pages 373--389. Springer, 2008.

\bibitem[Fu et~al.(2021)Fu, Cheng, Lv, Jv, Kong, Chen, Hu, Xie, Wu, Bu, Xu, Du,
  and Chen]{fu2021aishell4}
Yihui Fu, Luyao Cheng, Shubo Lv, Yukai Jv, Yuxiang Kong, Zhuo Chen, Yanxin Hu,
  Lei Xie, Jian Wu, Hui Bu, Xin Xu, Jun Du, and Jingdong Chen.
\newblock {AISHELL-4}: An open source dataset for speech enhancement,
  separation, recognition and speaker diarization in conference scenario.
\newblock In \emph{Proc. Interspeech}, pages 3665--3669, 2021.

\bibitem[Fujita et~al.(2019)Fujita, Kanda, Horiguchi, Xue, Nagamatsu, and
  Watanabe]{fujita2019eend}
Yusuke Fujita, Naoyuki Kanda, Shota Horiguchi, Yawen Xue, Kenji Nagamatsu, and
  Shinji Watanabe.
\newblock End-to-end neural speaker diarization with self-attention.
\newblock In \emph{Proc. IEEE ASRU}, pages 296--303, 2019.

\bibitem[Garofolo et~al.(2002)Garofolo, Fiscus, Martin, Pallett, and
  Przybocki]{garofolo2002rt}
John Garofolo, Jonathan~G. Fiscus, Alvin Martin, David Pallett, and Mark
  Przybocki.
\newblock {NIST} rich transcription 2002 evaluation: A preview.
\newblock In \emph{Proc. LREC}, pages 655--659, 2002.

\bibitem[Han et~al.(2025)Han, Landini, Rohdin, Silnova, D{\'i}ez, and
  Burget]{han2025diarizen}
Jiangyu Han, Federico Landini, Johan Rohdin, Anna Silnova, Mireia D{\'i}ez, and
  Luk{\'a}{\v{s}} Burget.
\newblock Leveraging self-supervised learning for speaker diarization.
\newblock In \emph{Proc. IEEE ICASSP}, pages 1--5, 2025.

\bibitem[Heldner and Edlund(2010)]{heldner2010pauses}
Mattias Heldner and Jens Edlund.
\newblock Pauses, gaps and overlaps in conversations.
\newblock \emph{Journal of Phonetics}, 38\penalty0 (4):\penalty0 555--568,
  2010.

\bibitem[Horiguchi et~al.(2022)Horiguchi, Fujita, Watanabe, Xue, and
  Garcia]{horiguchi2022eend_eda}
Shota Horiguchi, Yusuke Fujita, Shinji Watanabe, Yawen Xue, and Paola Garcia.
\newblock Encoder-decoder based attractors for end-to-end neural diarization.
\newblock \emph{IEEE/ACM Transactions on Audio, Speech, and Language
  Processing}, 30:\penalty0 1493--1507, 2022.

\bibitem[Huo et~al.(2026)Huo, Shao, and Zhang]{huo2026tagspeech}
Mingyue Huo, Yiwen Shao, and Yuheng Zhang.
\newblock {TagSpeech}: End-to-end multi-speaker {ASR} and diarization with
  fine-grained temporal grounding.
\newblock In \emph{Proc. ACL (Long Papers)}, pages 41847--41862, 2026.

\bibitem[{inclusionAI Ling Team}(2025)]{ling2025icepop}
{inclusionAI Ling Team}.
\newblock Every step evolves: Scaling reinforcement learning for trillion-scale
  thinking model.
\newblock \emph{arXiv preprint arXiv:2510.18855}, 2025.

\bibitem[Kanda et~al.(2020)Kanda, Gaur, Wang, Meng, and
  Yoshioka]{kanda2020serialized}
Naoyuki Kanda, Yashesh Gaur, Xiaofei Wang, Zhong Meng, and Takuya Yoshioka.
\newblock Serialized output training for end-to-end overlapped speech
  recognition.
\newblock In \emph{Proc. Interspeech}, pages 2797--2801, 2020.

\bibitem[Kanda et~al.(2021)Kanda, Ye, Gaur, Wang, Meng, Chen, and
  Yoshioka]{kanda2021saasr}
Naoyuki Kanda, Guoli Ye, Yashesh Gaur, Xiaofei Wang, Zhong Meng, Zhuo Chen, and
  Takuya Yoshioka.
\newblock End-to-end speaker-attributed {ASR} with {Transformer}.
\newblock In \emph{Proc. Interspeech}, pages 4413--4417, 2021.

\bibitem[Kanda et~al.(2022)Kanda, Wu, Wu, Xiao, Meng, Wang, Gaur, Chen, Li, and
  Yoshioka]{kanda2022tsot}
Naoyuki Kanda, Jian Wu, Yu~Wu, Xiong Xiao, Zhong Meng, Xiaofei Wang, Yashesh
  Gaur, Zhuo Chen, Jinyu Li, and Takuya Yoshioka.
\newblock Streaming multi-talker {ASR} with token-level serialized output
  training.
\newblock In \emph{Proc. Interspeech}, pages 3774--3778, 2022.

\bibitem[{KimiTeam}(2025)]{kimi2025audio}
{KimiTeam}.
\newblock {Kimi-Audio} technical report.
\newblock \emph{arXiv preprint arXiv:2504.18425}, 2025.

\bibitem[Kwon et~al.(2023)Kwon, Li, Zhuang, Sheng, Zheng, Yu, Gonzalez, Zhang,
  and Stoica]{kwon2023vllm}
Woosuk Kwon, Zhuohan Li, Siyuan Zhuang, Ying Sheng, Lianmin Zheng, Cody~Hao Yu,
  Joseph~E. Gonzalez, Hao Zhang, and Ion Stoica.
\newblock Efficient memory management for large language model serving with
  {PagedAttention}.
\newblock In \emph{Proc. ACM SOSP}, pages 611--626, 2023.

\bibitem[Landini et~al.(2022)Landini, Profant, D{\'i}ez, and
  Burget]{landini2022vbx}
Federico Landini, J{\'a}n Profant, Mireia D{\'i}ez, and Luk{\'a}{\v{s}} Burget.
\newblock Bayesian {HMM} clustering of x-vector sequences ({VBx}) in speaker
  diarization: Theory, implementation and analysis on standard tasks.
\newblock \emph{Computer Speech \& Language}, 71:\penalty0 101254, 2022.

\bibitem[Levinson and Torreira(2015)]{levinson2015timing}
Stephen~C. Levinson and Francisco Torreira.
\newblock Timing in turn-taking and its implications for processing models of
  language.
\newblock \emph{Frontiers in Psychology}, 6:\penalty0 731, 2015.

\bibitem[Lin et~al.(2026)Lin, Wang, Sun, Xie, Xie, Liu, Zhang, and
  Xie]{lin2026speakerreasoner}
Zhennan Lin, Shuai Wang, Zhaokai Sun, Pengyuan Xie, Chuan Xie, Jie Liu, Qiang
  Zhang, and Lei Xie.
\newblock {Speaker-Reasoner}: Scaling interaction turns and reasoning patterns
  for timestamped speaker-attributed {ASR}.
\newblock \emph{arXiv preprint arXiv:2604.03074}, 2026.

\bibitem[Ma et~al.(2025)Ma, Zhang, Zhao, Song, Wang, Sui, and Luo]{ma2025r3}
Wenhan Ma, Hailin Zhang, Liang Zhao, Yifan Song, Yudong Wang, Zhifang Sui, and
  Fuli Luo.
\newblock Stabilizing {MoE} reinforcement learning by aligning training and
  inference routers.
\newblock \emph{arXiv preprint arXiv:2510.11370}, 2025.

\bibitem[Medennikov et~al.(2025)Medennikov, Park, Wang, Huang, Dhawan, Wang,
  Balam, and Ginsburg]{medennikov2025streamingsortformer}
Ivan Medennikov, Taejin Park, Weiqing Wang, He~Huang, Kunal Dhawan, Jinhan
  Wang, Jagadeesh Balam, and Boris Ginsburg.
\newblock Streaming {Sortformer}: Speaker cache-based online speaker
  diarization with arrival-time ordering.
\newblock In \emph{Proc. Interspeech}, pages 5238--5242, 2025.

\bibitem[Medennikov et~al.(2026)Medennikov, Park, Timofeeva, Huang, Polok,
  Kostandian, Wang, Gao, Balam, and Ginsburg]{medennikov2026nemotron3diar}
Ivan Medennikov, Taejin Park, Tatiana Timofeeva, He~Huang, Alexander Polok,
  Sofia Kostandian, Weiqing Wang, Dongji Gao, Jagadeesh Balam, and Boris
  Ginsburg.
\newblock {Nemotron 3 Diarization}: Advancing the accuracy-efficiency frontier
  in streaming speaker diarization.
\newblock \emph{arXiv preprint arXiv:2611.12246}, 2026.

\bibitem[{Microsoft Research}(2026)]{vibevoice2026asr}
{Microsoft Research}.
\newblock {VibeVoice-ASR} technical report.
\newblock \emph{arXiv preprint arXiv:2601.18184}, 2026.

\bibitem[Mu et~al.(2026)Mu, Shi, Wang, Guo, He, Cheng, Xi, Xu, and
  Xie]{mu2026diascriber}
Bingshen Mu, Xian Shi, Xiong Wang, Zhifang Guo, Ting He, Xize Cheng, Yu~Xi, Jin
  Xu, and Lei Xie.
\newblock {DiaScriber}: A speech {LLM} for joint diarization and transcription
  in multi-speaker scenarios.
\newblock \emph{arXiv preprint arXiv:2608.22796}, 2026.

\bibitem[{OpenMOSS Team}(2026)]{moss2026transcribe}
{OpenMOSS Team}.
\newblock {MOSS Transcribe Diarize} technical report.
\newblock \emph{arXiv preprint arXiv:2601.01554}, 2026.

\bibitem[Pan et~al.(2026)Pan, Li, Lin, Zheng, and Metze]{pan2026streamingrlvr}
Jing Pan, Ruizhi Li, Ju~Lin, Jing Zheng, and Florian Metze.
\newblock Low-latency {LLM}-based streaming multi-talker {ASR} with verifiable
  rewards.
\newblock \emph{arXiv preprint arXiv:2611.19136}, 2026.

\bibitem[Panayotov et~al.(2015)Panayotov, Chen, Povey, and
  Khudanpur]{panayotov2015librispeech}
Vassil Panayotov, Guoguo Chen, Daniel Povey, and Sanjeev Khudanpur.
\newblock {LibriSpeech}: An {ASR} corpus based on public domain audio books.
\newblock In \emph{Proc. IEEE ICASSP}, pages 5206--5210, 2015.

\bibitem[Park et~al.(2025)Park, Medennikov, Dhawan, Wang, Huang, Koluguri,
  Puvvada, Balam, and Ginsburg]{park2025sortformer}
Taejin Park, Ivan Medennikov, Kunal Dhawan, Weiqing Wang, He~Huang, Nithin~Rao
  Koluguri, Krishna~C. Puvvada, Jagadeesh Balam, and Boris Ginsburg.
\newblock {Sortformer}: A novel approach for permutation-resolved speaker
  supervision in speech-to-text systems.
\newblock In \emph{Proc. ICML}, volume 267, pages 48153--48169. PMLR, 2025.

\bibitem[Peng et~al.(2026{\natexlab{a}})Peng, Chen, Li, Wang, Li, Ma, Xi, Du,
  Yu, and Wang]{peng2026gstar}
Jing Peng, Ziyi Chen, Haoyu Li, Yucheng Wang, Mengtian Li, Duo Ma, Yu~Xi,
  Yunfan Du, Kai Yu, and Shuai Wang.
\newblock {G-STAR}: End-to-end global speaker-tracking attributed recognition.
\newblock In \emph{Findings of EMNLP}, pages 36267--36276, 2026{\natexlab{a}}.

\bibitem[Peng et~al.(2026{\natexlab{b}})Peng, Du, Wang, Wang, Li, Liu, Chen,
  Xie, Sun, Wang, Wen, Chen, Gu, Li, Guo, Li, Liu, Wang, Xi, Zhou, Zhou, Lu,
  Wang, and Yu]{peng2026sureeval}
Jing Peng, Junhao Du, Yixuan Wang, Bowen Wang, Hanqi Li, Chaolei Liu, Weihan
  Chen, Haohui Xie, Ruichen Sun, Chenghao Wang, Wen Wen, Guanyu Chen, Xiaoyu
  Gu, Haoyu Li, Yiwei Guo, Bohan Li, Tao Liu, Yucheng Wang, Yu~Xi, Yihua Zhou,
  Qiang Zhou, Feng Lu, Shuai Wang, and Kai Yu.
\newblock {SURE-EVAL}: A systematic and unified agentic framework for
  reproducible evaluation.
\newblock \emph{arXiv preprint arXiv:2609.39030}, 2026{\natexlab{b}}.

\bibitem[Peng et~al.(2026{\natexlab{c}})Peng, Wang, Li, Guo, Wang, Fang, Xi,
  Li, Li, Zhang, Wang, and Yu]{peng2026speechllm_survey}
Jing Peng, Yucheng Wang, Bohan Li, Yiwei Guo, Hankun Wang, YanGui Fang, Yu~Xi,
  Haoyu Li, Xu~Li, Ke~Zhang, Shuai Wang, and Kai Yu.
\newblock A survey on speech large language models for understanding.
\newblock \emph{IEEE Journal of Selected Topics in Signal Processing},
  20\penalty0 (1):\penalty0 2--31, 2026{\natexlab{c}}.

\bibitem[Polok et~al.(2026{\natexlab{a}})Polok, Klement, Cornell, Wiesner,
  {\v{C}}ernock{\'y}, Khudanpur, and Burget]{polok2026sedicow}
Alexander Polok, Dominik Klement, Samuele Cornell, Matthew Wiesner, Jan
  {\v{C}}ernock{\'y}, Sanjeev Khudanpur, and Luk{\'a}{\v{s}} Burget.
\newblock {SE-DiCoW}: Self-enrolled diarization-conditioned {Whisper}.
\newblock In \emph{Proc. IEEE ICASSP}, pages 16712--16716, 2026{\natexlab{a}}.

\bibitem[Polok et~al.(2026{\natexlab{b}})Polok, Klement, Kocour, Han, Landini,
  Yusuf, Wiesner, Khudanpur, {\v{C}}ernock{\'y}, and Burget]{polok2026dicow}
Alexander Polok, Dominik Klement, Martin Kocour, Jiangyu Han, Federico Landini,
  Bolaji Yusuf, Matthew Wiesner, Sanjeev Khudanpur, Jan {\v{C}}ernock{\'y}, and
  Luk{\'a}{\v{s}} Burget.
\newblock {DiCoW}: Diarization-conditioned {Whisper} for target speaker
  automatic speech recognition.
\newblock \emph{Computer Speech \& Language}, 95:\penalty0 101841,
  2026{\natexlab{b}}.

\bibitem[Polok et~al.(2026{\natexlab{c}})Polok, Klement, Medennikov, Laurent,
  P{\'a}lka, Cornell, Watanabe, Khudanpur, Balam, {\v{C}}ernock{\'y}, Burget,
  and Wiesner]{polok2026pandemonium}
Alexander Polok, Dominik Klement, Ivan Medennikov, Antoine Laurent, Petr
  P{\'a}lka, Samuele Cornell, Shinji Watanabe, Sanjeev Khudanpur, Jagadeesh
  Balam, Jan {\v{C}}ernock{\'y}, Luk{\'a}{\v{s}} Burget, and Matthew Wiesner.
\newblock {Pandemonium}: Longform target-speaker speech recognition with
  cross-speaker interactions.
\newblock \emph{arXiv preprint arXiv:2611.10659}, 2026{\natexlab{c}}.

\bibitem[Polok et~al.(2026{\natexlab{d}})Polok, Medennikov, {\v{C}}ernock{\'y},
  Watanabe, Burget, and Cornell]{polok2026fastmss}
Alexander Polok, Ivan Medennikov, Jan {\v{C}}ernock{\'y}, Shinji Watanabe,
  Luk{\'a}{\v{s}} Burget, and Samuele Cornell.
\newblock Mind the gap: Impact of synthetic conversational data on multi-talker
  {ASR} and speaker diarization.
\newblock In \emph{Proc. Interspeech}, pages 294--299, 2026{\natexlab{d}}.

\bibitem[{Qwen Team}(2025)]{qwen2025omni}
{Qwen Team}.
\newblock {Qwen3-Omni} technical report.
\newblock \emph{arXiv preprint arXiv:2509.17765}, 2025.

\bibitem[Radford et~al.(2023)Radford, Kim, Xu, Brockman, McLeavey, and
  Sutskever]{radford2023whisper}
Alec Radford, Jong~Wook Kim, Tao Xu, Greg Brockman, Christine McLeavey, and
  Ilya Sutskever.
\newblock Robust speech recognition via large-scale weak supervision.
\newblock In \emph{Proc. ICML}, volume 202, pages 28492--28518. PMLR, 2023.

\bibitem[Samarakoon and Zhu(2026)]{samarakoon2026beyondder}
Lahiru Samarakoon and Hongxu Zhu.
\newblock Beyond {DER}: Speaker counting in crowded end-to-end diarization.
\newblock \emph{arXiv preprint arXiv:2609.27315}, 2026.
\newblock Accepted to IEEE SLT 2026.

\bibitem[Shao et~al.(2024)Shao, Wang, Zhu, Xu, Song, Bi, Zhang, Zhang, Li, Wu,
  and Guo]{shao2024deepseekmath}
Zhihong Shao, Peiyi Wang, Qihao Zhu, Runxin Xu, Junxiao Song, Xiao Bi, Haowei
  Zhang, Mingchuan Zhang, Y.~K. Li, Y.~Wu, and Daya Guo.
\newblock {DeepSeekMath}: Pushing the limits of mathematical reasoning in open
  language models.
\newblock \emph{arXiv preprint arXiv:2402.03300}, 2024.

\bibitem[Shi et~al.(2026)Shi, Wang, Guo, Wang, Zhang, Zhang, Guo, Hao, Xi,
  Yang, Xu, Zhou, and Lin]{shi2026qwen3asr}
Xian Shi, Xiong Wang, Zhifang Guo, Yongqi Wang, Pei Zhang, Xinyu Zhang, Zishan
  Guo, Hongkun Hao, Yu~Xi, Baosong Yang, Jin Xu, Jingren Zhou, and Junyang Lin.
\newblock {Qwen3-ASR} technical report.
\newblock \emph{arXiv preprint arXiv:2601.21337}, 2026.

\bibitem[Su et~al.(2024)Su, Ahmed, Lu, Pan, Wen, and Liu]{su2024roformer}
Jianlin Su, Murtadha Ahmed, Yu~Lu, Shengfeng Pan, Bo~Wen, and Yunfeng Liu.
\newblock {RoFormer}: Enhanced {Transformer} with rotary position embedding.
\newblock \emph{Neurocomputing}, 568:\penalty0 127063, 2024.

\bibitem[Tranter et~al.(2003)Tranter, Yu, Reynolds, Evermann, Kim, and
  Woodland]{tranter2003diarization}
Sue Tranter, Kai Yu, Douglas Reynolds, Gunnar Evermann, Do~Yeong Kim, and
  Philip Woodland.
\newblock An investigation into the interactions between speaker diarisation
  systems and automatic speech transcription.
\newblock Technical Report CUED/F-INFENG/TR-464, Cambridge University
  Engineering Department, 2003.

\bibitem[Van~Segbroeck et~al.(2020)Van~Segbroeck, Zaid, Kutsenko, Huerta,
  Nguyen, Luo, Hoffmeister, Trmal, Omologo, and Maas]{vansegbroeck2020dipco}
Maarten Van~Segbroeck, Ahmed Zaid, Ksenia Kutsenko, Cirenia Huerta, Tinh
  Nguyen, Xuewen Luo, Bj{\"o}rn Hoffmeister, Jan Trmal, Maurizio Omologo, and
  Roland Maas.
\newblock {DiPCo} -- {Dinner Party Corpus}.
\newblock In \emph{Proc. Interspeech}, pages 434--436, 2020.

\bibitem[Vinnikov et~al.(2024)Vinnikov, Ivry, Hurvitz, Abramovski, Koubi,
  Gurvich, Peer, Xiao, Elizalde, Kanda, Wang, Shaer, Yagev, Asher,
  Sivasankaran, Gong, Tang, Wang, and Krupka]{vinnikov2024notsofar}
Alon Vinnikov, Amir Ivry, Aviv Hurvitz, Igor Abramovski, Sharon Koubi, Ilya
  Gurvich, Shai Peer, Xiong Xiao, Benjamin Elizalde, Naoyuki Kanda, Xiaofei
  Wang, Shalev Shaer, Stav Yagev, Yossi Asher, Sunit Sivasankaran, Yifan Gong,
  Min Tang, Huaming Wang, and Eyal Krupka.
\newblock {NOTSOFAR-1} challenge: New datasets, baseline, and tasks for distant
  meeting transcription.
\newblock In \emph{Proc. Interspeech}, pages 5003--5007, 2024.

\bibitem[von Neumann et~al.(2023)von Neumann, Boeddeker, Delcroix, and
  Haeb-Umbach]{vonneumann2023meeteval}
Thilo von Neumann, Christoph Boeddeker, Marc Delcroix, and Reinhold
  Haeb-Umbach.
\newblock {MeetEval}: A toolkit for computation of word error rates for meeting
  transcription systems.
\newblock In \emph{Proc. CHiME-7 Workshop}, pages 27--32, 2023.

\bibitem[Wang et~al.(2023)Wang, Liang, Wang, Chen, Zhang, Xiang, Deng, and
  Qian]{wang2023wespeaker}
Hongji Wang, Chengdong Liang, Shuai Wang, Zhengyang Chen, Binbin Zhang,
  Xu~Xiang, Yanlei Deng, and Yanmin Qian.
\newblock {WeSpeaker}: A research and production oriented speaker embedding
  learning toolkit.
\newblock In \emph{Proc. IEEE ICASSP}, pages 1--5, 2023.

\bibitem[Wang et~al.(2024)Wang, Huang, Zhao, Clark, Xia, and
  Liao]{wang2024diarizationlm}
Quan Wang, Yiling Huang, Guanlong Zhao, Evan Clark, Wei Xia, and Hank Liao.
\newblock {DiarizationLM}: Speaker diarization post-processing with large
  language models.
\newblock In \emph{Proc. Interspeech}, pages 3754--3758, 2024.

\bibitem[Xu et~al.(2026)Xu, Jia, Huang, Chen, Li, Liu, Xie, Tang, and
  Hu]{xu2026fireredasr2s}
Kaituo Xu, Yan Jia, Kai Huang, Junjie Chen, Wenpeng Li, Kun Liu, Feng-Long Xie,
  Xu~Tang, and Yao Hu.
\newblock {FireRedASR2S}: A state-of-the-art industrial-grade all-in-one
  automatic speech recognition system.
\newblock \emph{arXiv preprint arXiv:2603.10420}, 2026.

\bibitem[Yu et~al.(2022)Yu, Zhang, Fu, Xie, Zheng, Du, Huang, Guo, Yan, Ma, Xu,
  and Bu]{yu2022m2met}
Fan Yu, Shiliang Zhang, Yihui Fu, Lei Xie, Siqi Zheng, Zhihao Du, Weilong
  Huang, Pengcheng Guo, Zhijie Yan, Bin Ma, Xin Xu, and Hui Bu.
\newblock {M2MeT}: The {ICASSP} 2022 multi-channel multi-party meeting
  transcription challenge.
\newblock In \emph{Proc. IEEE ICASSP}, pages 6167--6171, 2022.

\bibitem[Zheng et~al.(2025)Zheng, Liu, Li, Chen, Yu, Gao, Dang, Liu, Men, Yang,
  Zhou, and Lin]{zheng2025gspo}
Chujie Zheng, Shixuan Liu, Mingze Li, Xiong-Hui Chen, Bowen Yu, Chang Gao, Kai
  Dang, Yuqiong Liu, Rui Men, An~Yang, Jingren Zhou, and Junyang Lin.
\newblock Group sequence policy optimization.
\newblock \emph{arXiv preprint arXiv:2507.18071}, 2025.

\bibitem[Zheng et~al.(2026)Zheng, Lin, Tian, Li, Lin, Xiao, and
  Tu]{zheng2026balancing}
Naijun Zheng, Yuke Lin, Sanli Tian, Mengtian Li, Zhiwei Lin, Longshuai Xiao,
  and Dandan Tu.
\newblock Balancing {ASR} and diarization in end-to-end {LLMs} for multi-talker
  speech recognition.
\newblock In \emph{Proc. Interspeech}, pages 6078--6082, 2026.

\end{thebibliography}

\clearpage
\appendix

% ==============================================================================
\section{Reference Pause Fairness: Original Raw vs.\ 600 ms DER Decomposition}
\label{app:raw_vs_600}
% ==============================================================================

A natural question regarding any reference pause-normalization protocol is whether splitting single-speaker silences $> 600\text{ ms}$ via FireRedVAD favors a particular model family. Table~\ref{tab:app_raw_vs_600} reports the complete MeetEval \texttt{DER@0.25s} decomposition into Missed Speech (\texttt{Miss}), False Alarm (\texttt{FA}), and Speaker Confusion (\texttt{Conf}) across all six Short and Long meeting splits under both the unmodified \textbf{Original Raw} corpus annotations and our frozen \textbf{600 ms Normalized} reference.

\begin{table}[h]
\centering
\caption{Comparison of unmodified \textbf{Original Raw} vs.\ frozen \textbf{600 ms Normalized} reference scoring across all six Short and Long meeting splits using identical model predictions. Each cell reports \texttt{DER@0.25s} (\texttt{Miss} / \texttt{FA} / \texttt{Conf}) in \%.}
\label{tab:app_raw_vs_600}
\small
\setlength{\tabcolsep}{4.0pt}
\resizebox{\textwidth}{!}{%
\begin{tabular}{llcc}
\toprule
\textbf{Split} & \textbf{Model} & \textbf{Original Raw: DER (Miss / FA / Conf)} & \textbf{600 ms Normalized: DER (Miss / FA / Conf)} \\
\midrule
\multirow{5}{*}{\textbf{AMI Short}}
& Nemotron-3.5-Transcribe & 24.05 (23.29 / 0.39 / 0.37) & 23.11 (22.32 / 0.41 / 0.38) \\
& GPT-6.3 Astra & 21.35 (19.05 / 1.29 / 1.01) & 21.31 (18.65 / 1.63 / 1.03) \\
& MOSS-Transcribe-Diarize & 16.12 (14.67 / 0.77 / 0.68) & 16.39 (14.49 / 1.21 / 0.70) \\
& Qwen3.1-ASR-Flash & 9.41 (5.41 / 2.22 / 1.79) & 10.03 (5.35 / 2.87 / 1.82) \\
& \textbf{dots.scribe (Ours)} & \textbf{9.27} (7.18 / 1.16 / 0.93) & \textbf{9.54} (6.97 / 1.63 / 0.94) \\
\midrule
\multirow{5}{*}{\textbf{AliMeeting Short}}
& GPT-6.3 Astra & 16.64 (13.49 / 0.78 / 2.37) & 16.70 (13.36 / 0.95 / 2.39) \\
& Nemotron-3.5-Transcribe & 10.62 (9.84 / 0.39 / 0.39) & 10.36 (9.52 / 0.45 / 0.39) \\
& Qwen3.1-ASR-Flash & 6.87 (3.80 / 0.87 / 2.20) & 7.06 (3.76 / 1.09 / 2.21) \\
& MOSS-Transcribe-Diarize & 6.26 (4.39 / 0.45 / 1.42) & 6.42 (4.32 / 0.66 / 1.44) \\
& \textbf{dots.scribe (Ours)} & \textbf{5.31} (3.11 / 0.69 / 1.51) & \textbf{5.50} (3.05 / 0.92 / 1.52) \\
\midrule
\multirow{5}{*}{\textbf{AISHELL-4 Short}}
& GPT-6.3 Astra & 12.97 (10.87 / 0.72 / 1.38) & 12.83 (10.37 / 1.06 / 1.40) \\
& MOSS-Transcribe-Diarize & 5.69 (3.29 / 1.23 / 1.17) & 5.67 (2.86 / 1.64 / 1.17) \\
& Qwen3.1-ASR-Flash & 4.42 (1.73 / 1.45 / 1.24) & 4.78 (1.53 / 1.99 / 1.26) \\
& \textbf{dots.scribe (Ours)} & 4.18 (1.38 / 1.74 / 1.06) & 4.54 (1.19 / 2.30 / 1.06) \\
& Nemotron-3.5-Transcribe & \textbf{3.73} (1.78 / 1.24 / 0.71) & \textbf{4.09} (1.59 / 1.78 / 0.72) \\
\midrule
\multirow{4}{*}{\textbf{AMI Long}}
& Nemotron-3.5-Transcribe & 23.92 (23.20 / 0.36 / 0.36) & 22.98 (22.24 / 0.38 / 0.37) \\
& GPT-6.3 Astra & 19.82 (17.40 / 1.69 / 0.73) & 19.86 (17.06 / 2.06 / 0.73) \\
& MOSS-Transcribe-Diarize & 16.62 (15.30 / 0.68 / 0.63) & 16.80 (15.09 / 1.08 / 0.64) \\
& \textbf{dots.scribe (Ours)} & \textbf{8.79} (6.79 / 1.44 / 0.55) & \textbf{9.07} (6.59 / 1.92 / 0.55) \\
\midrule
\multirow{4}{*}{\textbf{AliMeeting Long}}
& GPT-6.3 Astra & 14.63 (12.19 / 1.21 / 1.24) & 14.80 (12.14 / 1.42 / 1.25) \\
& Nemotron-3.5-Transcribe & 10.18 (9.69 / 0.30 / 0.19) & 9.93 (9.37 / 0.37 / 0.19) \\
& MOSS-Transcribe-Diarize & 5.62 (4.59 / 0.46 / 0.57) & 5.80 (4.55 / 0.69 / 0.56) \\
& \textbf{dots.scribe (Ours)} & \textbf{4.37} (3.04 / 0.84 / 0.50) & \textbf{4.58} (3.00 / 1.08 / 0.50) \\
\midrule
\multirow{4}{*}{\textbf{AISHELL-4 Long}}
& GPT-6.3 Astra & 11.81 (9.68 / 0.86 / 1.27) & 11.86 (9.31 / 1.27 / 1.28) \\
& MOSS-Transcribe-Diarize & 5.31 (2.19 / 1.32 / 1.79) & 5.53 (1.92 / 1.81 / 1.81) \\
& Nemotron-3.5-Transcribe & 4.68 (2.12 / 1.10 / 1.46) & 5.00 (1.91 / 1.62 / 1.48) \\
& \textbf{dots.scribe (Ours)} & \textbf{4.13} (1.45 / 1.59 / 1.09) & \textbf{4.44} (1.23 / 2.11 / 1.10) \\
\midrule
\multirow{4}{*}{\textbf{6-Split Macro}}
& GPT-6.3 Astra & 16.20 (13.78 / 1.09 / 1.33) & 16.23 (13.48 / 1.40 / 1.35) \\
& Nemotron-3.5-Transcribe & 12.86 (11.65 / 0.63 / 0.58) & 12.58 (11.16 / 0.84 / 0.59) \\
& MOSS-Transcribe-Diarize & 9.27 (7.41 / 0.82 / 1.04) & 9.44 (7.21 / 1.18 / 1.06) \\
& \textbf{dots.scribe (Ours)} & \textbf{6.01} (3.83 / 1.24 / 0.94) & \textbf{6.28} (3.67 / 1.66 / 0.95) \\
\bottomrule
\end{tabular}%
}
\end{table}

Two conclusions follow from Table~\ref{tab:app_raw_vs_600}. First, \textbf{model rankings remain unchanged} between unmodified \texttt{Original Raw} and 600 ms normalized references on every split: \textbf{dots.scribe} ranks first on 5 of 6 splits and first overall under both protocols (\textbf{6.01\%} Raw macro DER and \textbf{6.28\%} 600 ms macro DER). Second, the 600 ms normalization trims artificial silence-bridging Miss errors for frame-tight diarizers such as Nemotron-3.5-Transcribe ($11.65\% \to 11.16\%$ macro Miss, lowering overall DER by $0.28\text{ pp}$) without entering the sub-500 ms collar-overlap zone analyzed in Section~\ref{sec:vad_protocol}.

\clearpage
% ==============================================================================
\section{Task Prompt and Output JSON Schema}
\label{app:prompt_schema}
% ==============================================================================

During both training and inference, \textbf{dots.scribe} uses a single fixed task prompt specifying the output JSON schema, speaker indexing rule, overlap representation, and non-thinking directive (\texttt{<no\_think>}), placed immediately before the interleaved decimal-timestamp and audio token stream (the open-source repository supplies the exact prompt file verbatim):

{\footnotesize
\begin{verbatim}
[System Prompt]
You are a strict multi-speaker speech transcriber. You must follow the
output schema and emit only valid JSON.

[User Prompt (English Specification)]
Transcribe the given audio into a multi-speaker JSON object:
1. Emit one valid JSON object only; no Markdown, code fences, or prose.
2. Index speakers as speaker_0, speaker_1, speaker_2, ... by order of
   first identifiable speech; keep IDs consistent across the recording.
3. Top-level keys must be strictly "speaker_count" (integer matching
   distinct speakers in segments) and "segments" (time-ordered list).
4. Each element of "segments" contains four required fields:
   - "speaker": string ("speaker_0", "speaker_1", ...)
   - "start_s": segment start time in seconds (rounded to 2 decimals)
   - "end_s":   segment end time in seconds (rounded to 2 decimals)
   - "text":    non-empty verbatim transcript in the original language
5. Order segments by ascending start_s (0 <= start_s < end_s). Output
   simultaneous speech from different speakers as separate overlapping
   entries; never alter timestamps to remove overlap. Ignore silence
   and non-speech noise.
<no_think>
\end{verbatim}
}

\paragraph{Representative Overlap JSON Output.}
Simultaneous turns are represented directly via overlapping \texttt{[start\_s, end\_s]} intervals without auxiliary tags (mid-recording excerpt from a 4-speaker session):
{\footnotesize
\begin{verbatim}
{
  "speaker_count": 4,
  "segments": [
    ...,
    {"speaker": "speaker_1", "start_s": 104.41, "end_s": 105.11,
     "text": "Yeah."},
    {"speaker": "speaker_0", "start_s": 105.88, "end_s": 107.11,
     "text": "Right, okay."},
    {"speaker": "speaker_3", "start_s": 106.51, "end_s": 109.61,
     "text": "If you come to a meeting, let's keep it short, but."},
    {"speaker": "speaker_1", "start_s": 108.61, "end_s": 112.28,
     "text": "But do you think that, that does anything to the productivity of the meeting?"},
    ...
  ]
}
\end{verbatim}
}

% ==============================================================================
\section{Qualitative High-Overlap Comparison}
\label{app:qualitative}
% ==============================================================================

Table~\ref{tab:app_qualitative} contrasts verbatim predictions on an official blind far-field excerpt from CHiME-8 NOTSOFAR-1 (\texttt{MTG\_32020\_sc\_plaza\_0}, $104.4\text{ s}$--$112.3\text{ s}$), where three participants overlap across two rapid turn transitions ($1.52\text{ s}$ ground-truth multi-speaker overlap). Both GPT-6.3 Astra and MOSS-Transcribe-Diarize transcribe the primary words accurately (explaining their competitive time-tolerant WER) yet strictly serialize every segment boundary ($105.93$--$106.69 \to 106.70$--$108.64 \to 108.72$--$112.16$), yielding $0.00\text{ s}$ predicted overlap and omitting overlapping backchannels. \textbf{dots.scribe} recovers both simultaneous overlap intervals ($[106.51, 107.11]$ and $[108.61, 109.61]$, $1.60\text{ s}$ total overlap) along with the short affirmative turn and trailing conjunction.

\begin{table}[!ht]
\centering
\caption{Verbatim qualitative comparison on a blind far-field multi-speaker overlap excerpt from CHiME-8 NOTSOFAR-1 (\texttt{MTG\_32020\_sc\_plaza\_0}, $104.4\text{ s}$--$112.3\text{ s}$). Overlapping intervals are highlighted in bold.}
\label{tab:app_qualitative}
\small
\setlength{\tabcolsep}{4.5pt}
\resizebox{\textwidth}{!}{%
\begin{tabular}{llp{0.53\textwidth}}
\toprule
\textbf{Source} & \textbf{Interval (Speaker)} & \textbf{Transcript} \\
\midrule
\multirow{5}{*}{\textbf{Reference}}
& \texttt{[104.46, 104.94]} (\texttt{spk\_1}) & Yeah. \\
& \textbf{\texttt{[105.82, 108.75]}} (\texttt{spk\_3}) & OK. If you come to a meeting let's keep it short \\
& \textbf{\texttt{[105.95, 106.98]}} (\texttt{spk\_0}) & Right OK. \\
& \textbf{\texttt{[108.60, 112.26]}} (\texttt{spk\_1}) & But do you think that that it does anything to the productivity of the meeting? \\
& \textbf{\texttt{[109.13, 109.47]}} (\texttt{spk\_3}) & but \\
\midrule
\multirow{4}{*}{\textbf{dots.scribe (Ours)}}
& \texttt{[104.41, 105.11]} (\texttt{spk\_1}) & Yeah. \\
& \textbf{\texttt{[105.88, 107.11]}} (\texttt{spk\_0}) & Right, okay. \\
& \textbf{\texttt{[106.51, 109.61]}} (\texttt{spk\_3}) & If you come to a meeting, let's keep it short, but. \\
& \textbf{\texttt{[108.61, 112.28]}} (\texttt{spk\_1}) & But do you think that, that does anything to the productivity of the meeting? \\
\midrule
\multirow{3}{*}{\textbf{GPT-6.3 Astra}}
& \texttt{[105.93, 106.69]} (\texttt{spk\_1}) & Right. Okay. \emph{(serialized; prior \texttt{Yeah.} dropped)} \\
& \texttt{[106.70, 108.64]} (\texttt{spk\_4}) & If you come to a meeting, let's keep it short. \emph{($0.00\text{ s}$ overlap)} \\
& \texttt{[108.72, 112.16]} (\texttt{spk\_2}) & But do you think that, that does anything to the productivity of the meeting? \\
\midrule
\multirow{3}{*}{\textbf{MOSS-Transcribe-Diarize}}
& \texttt{[105.94, 106.86]} (\texttt{spk\_0}) & Right, okay. \emph{(serialized; prior \texttt{Yeah.} dropped)} \\
& \texttt{[106.89, 108.66]} (\texttt{spk\_3}) & If you come to a meeting, let's keep it short. \emph{($0.00\text{ s}$ overlap)} \\
& \texttt{[108.69, 112.22]} (\texttt{spk\_1}) & Do you think that does anything to the productivity of the meeting? \\
\bottomrule
\end{tabular}%
}
\end{table}

\end{document}